\documentclass[aps, prb , reprint, superscriptaddress]{revtex4-2}
\usepackage{bbold}
\usepackage{amsmath}
\usepackage{comment} 

\usepackage[english]{babel}
\usepackage{graphicx}
\usepackage{caption}
\usepackage{subcaption}
\usepackage{mathtools}
\usepackage{hyperref}
\usepackage{tikz}
\hypersetup{ colorlinks=true, linkcolor=blue, citecolor=blue, urlcolor=blue}
\newcommand{\ket}[1]{|#1\rangle}
\newcommand{\bra}[1]{\langle#1|}
\usetikzlibrary{calc}

\usepackage{orcidlink}

\begin{document}

\title{A Theoretical Framework for Dye-Functionalized Photosynthetic Reaction Centers}
\author{J.~Wiercinski\orcidlink{0009-0004-3391-8093}}
\email{j.wiercinski@hw.ac.uk}
\thanks{These authors contributed equally to this work.}

\affiliation{SUPA, Institute of Photonics and Quantum Sciences, Heriot-Watt University, Edinburgh EH14 4AS, United Kingdom}
\author{R.~Labarile\orcidlink{0000-0003-0717-3679}}
\email{rossella.labarile@cnr.it}
\thanks{These authors contributed equally to this work.}
\affiliation{Consiglio Nazionale delle Ricerche, Istituto per i Processi Chimico Fisici, via E. Orabona 4, Bari, 70125, Italy}

\author{M.~Trotta\orcidlink{0000-0002-8220-4597}}
\affiliation{Consiglio Nazionale delle Ricerche, Istituto per i Processi Chimico Fisici, via E. Orabona 4, Bari, 70125, Italy}
\author{E.~M.~Gauger\orcidlink{0000-0003-1232-9885}}
\affiliation{SUPA, Institute of Photonics and Quantum Sciences, Heriot-Watt University, Edinburgh EH14 4AS, United Kingdom}

\begin{abstract}
    We develop an open quantum systems model of the reaction center of \textit{R. sphaeroides} that describes its photophysics in the visible part of the spectrum, and verify it using numerically exact methods. This model is then used to reproduce experimental results of functionalization with the light-emitting dye AE. This was shown experimentally to increase the photocycle rate of the reaction center due to efficient energy transfer from the dye to the reaction center, and thereby constitutes a promising route towards efficient bio-hybrid light-harvesting devices. 
    Using geometrical and chemical considerations, we calculate the binding probabilities for different candidate attachment sites of the functionalizing dye and use generalized FRET theory to calculate the efficiency of energy transfer from the dye to the reaction center. Comparing our results with experimental data, we find that an accurate modelling of the dye attachment is necessary for a reliable determination of the energy transfer efficiency in this bio-hybrid device. 
\end{abstract}

\maketitle
\begin{figure*}
    \centering
   \includegraphics[width=\linewidth]{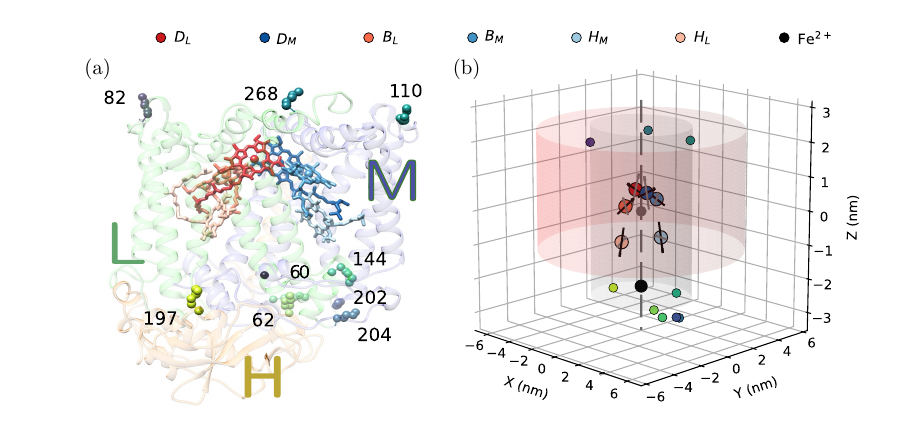}
    \caption{
    (a) Visualization of the three subunits L, M and H of the bacterial reaction center, including the protein scaffold. The pigments (identified in Tab.~\ref{tab:namingconvention_definition}) that are the basis for the photophysical model are shown together with the lysines, indicated with their numbers, which act as attachment sites for the functionalizing dyes. 
    (b) Abstracted model of the RC that forms the basis of the energy transfer simulations. The $Q_x$ and $Q_y$ transition dipoles are depicted as grey and black arrows, respectively. The boundaries of the volume that can be occupied by the sensitizing dyes are indicated by the grey and red cylinder. With respect to the pigment positions given in Tab.~\ref{tab:DipolePositionsOrientations}, the coordinate system is chosen such that the symmetry axis of the RC, that is the vector connecting the center of mass of the pigments (origin, grey dot) and the iron atom (black dot), coincides with the $z$-axis (grey dashed line).
    }
    \label{fig:figure1}
\end{figure*}

\section{Introduction}
Photosynthetic organisms, including plants, algae, and certain bacteria possess highly organized pigment-protein structures to convert solar energy into chemical energy through the process of photosynthesis.
In \textit{Rhodobacter sphaeroides}, the photosynthetic apparatus is organized into three main types of transmembrane pigment–protein complexes: the peripheral light-harvesting complex LH2, the core antenna complex LH1, and the reaction center (RC) \cite{VERMEGLIO1999435, Cogdell_Gall_Kohler_2006}. Together, these complexes form a hierarchical energy-transfer system in which photons are initially absorbed by the antenna complexes, and the resulting excitation energy is funnelled towards the RC, where charge separation initiates the photochemical reaction \cite{Cogdell_Gall_Kohler_2006, Hu1998}. The striking intricacy and high organization of these natural light-harvesting systems have stimulated extensive theoretical and experimental research into the mechanisms underlying excitation-energy transport\cite{engel_evidence_2007, doi:10.1021/jp963777g, jordanides_electronic_2004, van_brederode_multiple_1999, raszewski_light_2008}. In particular, quantum theoretical approaches have been employed to predict and understand the high-efficiency of the transport process both between \cite{ritz_kinetics_2001, baghbanzadeh_distinguishing_2016, strumpfer_excited_2012} as well as within \cite{kundu_tight_2022, 10.1021/acs.jpclett.5c02108, kulkarni_theory_2025} the multi-chromophoric structures and ascertain the impact of excitation delocalization across multiple pigments. These studies have provided insights into the physical principles governing energy transport and have inspired the design of next-generation light-harvesting devices \cite{higgins_superabsorption_2014, brown_light_2019, werren_light_2023, mattiotti_bio-inspired_2021, burgess_engineering_2025, 10.1063/1.5040898, 10.1063/1.4932307, 10.1063/1.5009903, lim_vibronic_2015}.
Beyond their biological function or their attractiveness for conceptual understanding, these photosynthetic components themselves are also attractive building blocks for the development of light-sensitive biohybrid photonic and optoelectronic materials \cite{Wang_2013}.

In particular, coupling an external chromophore to the photosynthetic complex offers a route to combine the efficient light-harvesting and energy-transfer properties of the biological systems with the tunable optical properties of artificial dyes \cite{milano_enhancing_2012,Springer201210.1021/ja207390y} and quantum dots \cite{https://doi.org/10.1002/anie.201003067}. Such functionalization can provide additional control over the spectral range, excitation pathways, and energy-flow landscape of the resulting hybrid system \cite{operamolla_garnishing_2015}. 

However, although sensitization can be experimentally demonstrated, a rigorous microscopic model capable of quantitatively predicting energy-transfer rates in these biohybrid systems is still lacking. In particular, the relationship between chromophore binding sites and energy-transfer efficiency remains insufficiently understood, limiting the ability to predict and optimize the performance of these hybrid architectures.
%

In this letter, we close the gap between experimental success and theory by developing a full quantum mechanical model of the reaction center and its sensitizing dye. We go beyond previous work that addressed the near-infrared portion of the RC spectrum \cite{strumpfer_excited_2012, sener_structural_2009, baghbanzadeh_distinguishing_2016} and include  the visible region of the absorption spectrum. For this, we build an electronic Hamilton operator for the RC and a model of its vibronic interactions that explicitly includes both the $Q_x$ and $Q_y$ transitions of the pigments. We are thus able to present the first numerically exact calculation of the RC absorption spectrum that covers the visible and the near infrared. Extending accurate models to the previously unresolved visible region allows us to model RC-functionalization with red-emitting dyes. 
    
Considering the approximate size of the dye and its chemical structure, we obtain estimates for the probability of dye occupancy at the chemically identified binding sites. We further select aryleneethynylene (AE) as a representative functionalizing dye and calculate the corresponding energy transfer rates using generalized F\"orster energy transfer (GFRET) theory \cite{sumi_theory_1999, ma_forster_2015} to obtain predictions for the position-and-orientation-averaged transfer efficiency. Our modelling is validated by the excellent agreement of our results and experimental data from Ref.~\citenum{milano_enhancing_2012}. We have thus established a framework that allows the prediction of energy transfer and functionalization efficiency of various sensitizing dyes with different photophysical properties that also allows adaptation to different candidates for binding sites.
\section{Theoretical model of the Reaction Center}\label{sec:methods:hamiltonian}
The RC is a transmembrane pigment–protein complex composed of three protein subunits (L, M, and H), with the L and M subunits forming the transmembrane core that hosts the photochemical pigments, which are bacteriochlorophyll \textit{a} (BChl \textit{a}), bacteriopheophytin (BPheo), ubiquinone-10 (UQ-10), and also a non-heme Fe$^{2+}$ ion. This complex is depicted in Fig.~\ref{fig:figure1} (a).

To describe light emission and absorption, we construct a six-pigment Hamiltonian that describes the four BChl \textit{a} and two BPheo. We have obtained the pigment positions from crystallographic structure data deposited in the Protein Data Bank, specifically, from entry 1AIJ \cite{Berman2000Protein}. Two of the four BChl \textit{a} are strongly bound in a J-dimer configuration and form the so-called special pair \cite{baghbanzadeh_distinguishing_2016, strumpfer_excited_2012}, labelled $P_L$ and $P_M$, where $L$ and $M$ form the two branches of the horseshoe-shaped photoactive aggregate (see Fig.~\ref{fig:figure1} (b)). The remaining two BChls $B_L$ and $B_M$ form the accessory pair, and the two BPheo are named $H_L$ and $H_M$ following convention \cite{strumpfer_excited_2012}. The identification of the six pigments in the Protein Data Bank entry 1AIJ is presented in Tab.~\ref{tab:namingconvention_definition}. 

\begin{figure*}
    \centering
    \includegraphics[width=0.8\linewidth]{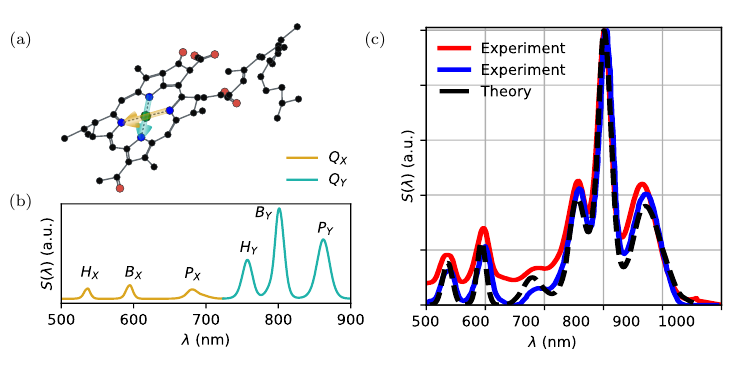}
    \caption{(a) Structure of a representative BChl \textit{a} molecule contained in the RC structure. The arrows indicate the two dipole moments.
    (b) Absorption spectrum of the RC, decomposed into the $Q_x$ and $Q_y$ band in the absence of energetic disorder. The peaks of the two bands are labelled based on the main contributing pigment type (Special Pair, Accessory pair, BPheo).
    (c) Absorption spectrum of the RC, including both the $Q_x$ and the $Q_y$ bands, the solid lines are taken from Ref.~\citenum{milano_enhancing_2012} (red line) and Ref.~\citenum{gall_effect_2001} (blue line), the dashed line corresponds to the prediction of the theory model.}
    \label{fig:fig2}
\end{figure*}

As depicted in Fig.~\ref{fig:fig2} (a), each pigment carries two orthogonal transition dipole moments, commonly referred to as $Q_x$ and $Q_y$, where the $Q_y$ transition is energetically lower and has an absorption cross section that is approximately $4 \times$ larger than that of the $Q_x$ band, which can be inferred from the area under the $Q_x$ absorption peaks \cite{anda_q_2019, seibt_signatures_2023}. Structural models of the RC, sometimes including the surrounding LH1 structure, have been created before with various rigour, for example in Refs.~\citenum{sener_structural_2009, strumpfer_excited_2012, baghbanzadeh_distinguishing_2016}, however, only taking into account the $Q_y$-transitions, as these are the most relevant for exciton transport in the full photosynthetic complex. Here, we extend the model to the $Q_x$ transitions, as is essential for the description of functionalization in the visible range. 

We obtain both $Q_x$ and $Q_y$-transition dipole positions and orientations via the following procedure: the transition dipole moment of BChl \textrm{\textit{a}} is localized at the position of the Mg$^{2+}$ ion within the BChl ring \cite{sener_structural_2009} and the orientation of the transition dipole moment is given by the vector connecting different nitrogen atoms in the conjugated ring structure of a pigment (see Fig.~\ref{fig:fig2} (a)). Specifically, these are the $N_a$ and $N_c$ atoms for $Q_x$ and $N_d$ and $N_b$ for $Q_y$ \cite{sener_structural_2009, anda_q_2019}. We neglect minor deviations from this rule, that have been found via density-functional  \cite{oviedo_transition_2011}. The positions of the relevant atoms and the orientations of the pigment transition dipole moments are given in Tab.~\ref{tab:DipolePositionsOrientations}. To specify the positions and orientations of the BPheo transition dipole moments, we determine the center of mass position of the BPheo ring, see Supporting Information (SI) \cite{sm}, and obtain the transition dipole orientation from the same heuristic applied to BChl. Estimating the relative area under $750~$nm, we find that the magnitude of the BPheo transition dipole is  very similar to BChl \textit{a} and we henceforth assume them to be equal. This assumption produced good agreement between theory and experiment, both in previous works \cite{strumpfer_excited_2012}, as well as in the present study. For simplicity, we also assume the same transition dipole moment ratio between $Q_x$ and $Q_y$ for both BChl and BPheo.

Thus, the electronic Hamilton operator of the reaction center takes the form
\begin{align}
    H &= H^x + H^y + H^{xy} + H^{yx},\\
    H^{\alpha} &= \sum_m E^{\alpha}_m \ket{m, \alpha}\bra{m, \alpha} + {\sum_{mn}}^\prime V^{\alpha}_{mn} \ket{m, \alpha}\bra{n,\alpha}, \\
    H^{\alpha\beta} & = {\sum_{mn}}^\prime V^{\alpha\beta}_{mn}\ket{m, \alpha}\bra{n, \beta}.
\end{align}
The state $\ket{m, \alpha}$ ($\ket{n, \beta}$) refers to the exciton that occupies the $\alpha, \beta = x, y$ state at the $m$th site ($n$th site) of the reaction center. 
The site energies are labelled $E_m^{x/y}$, inter-site couplings between $x$ ($y$) transitions are referred to as $V_{mn}^{x (y)}$, and $V^{xy}_{mn}$ refers to the electronic coupling between the $Q_x$ and $Q_y$ dipoles of different sites. Often, the inter-site coupling can be obtained via the well known dipole-dipole coupling term ($\alpha = x, y$)
\begin{align}
    V^{\alpha\beta}_{mn} = C \left(\frac{\boldsymbol\mu_m^{\alpha}\cdot \boldsymbol\mu_n^\beta- 3(\boldsymbol\mu_m^\alpha\cdot\boldsymbol{\hat{r}}_{mn})(\boldsymbol\mu_n^\beta\cdot\boldsymbol{\hat{r}}_{mn})} {r_{mn}^3}\right),\label{eq:dipole-dipole-coupling}
\end{align}
where $\boldsymbol\mu_m^{\alpha}$ is the transition dipole moment of the $Q_\alpha$-transition of the $m$th dipole, and $\hat{\boldsymbol{r}}_{mn}$ and $r_{mn}$ are the orientation and magnitude of the distance vector between the sites $m$ and $n$. 
The prefactor $C = 146 798~\textrm{cm}^{-1}$\AA$^3$ is chosen in accordance with Ref.~\citenum{strumpfer_excited_2012}, using normalized transition dipole vectors such that $|\boldsymbol{\mu}_m^y|= 2|\boldsymbol{\mu}_m^x| = 1 $.
In the RC, distances between some BChl \textit{a} are too small to justify the dipole approximation implied by Eq.~\eqref{eq:dipole-dipole-coupling}. In this case, we use the values for the inter-site couplings of the $Q_y$ transitions specified by Ref.~\citenum{strumpfer_excited_2012} and listed in Tab.~\ref{tab:ElectronicHamiltonianParameters}. All couplings that are not explicitly shown there are calculated using Eq.~\eqref{eq:dipole-dipole-coupling}. From these values, we obtain the corresponding couplings between the $Q_x$ transition by scaling the $Q_y$ value by the relative dipole strength of $Q_x$ squared. We assume that the coupling between the $Q_x$ and $Q_y$ transitions of different pigments is of dipole-dipole type and is given by Eq.~\eqref{eq:dipole-dipole-coupling}. We assume no intra-pigment coupling, neglecting possible vibronic coupling discussed, for example, in Ref.~\citenum{reimers_assignment_2013, seibt_signatures_2023, keil_reassessing_2025}.

The $Q_y$ transition energies were initially obtained from Ref.~\citenum{strumpfer_excited_2012}, while the $Q_x$ energies are obtained through inspection of the experimental absorption spectrum. The values for the energy differences between $Q_x$ and $Q_y$ lie between $0.3-0.7$ eV and are consistent in order of magnitude with values calculated for Bchl $a$ in LH2 and LH3 \cite{anda_q_2019}. 
To better match the experimental data available to us, we have also adjusted the energies of the BChl \textit{a} that form the special pair to incorporate a 10~nm redshift of the corresponding absorption peak. All energies are listed in Tab.~\ref{tab:ElectronicHamiltonianParameters}. 

The pigments are surrounded by a protein scaffold and also interact with internal vibrations in the molecular structure and the solvent surrounding the RC. All act as a thermal bath leading to line broadening in the absorption and emission spectrum and causing thermalization across the RC complex. Following the standard approach, we model this environment via independent baths of a continuum of harmonic oscillator modes, each linearly coupled to the pigments, which facilitate fluctuations in their excited state energies ($\alpha = x, y$) \cite{strumpfer_excited_2012, lacroix_tensor_2026}
\begin{align}
    H_e^{m, \alpha} =& \hbar\int d\omega \omega b_{m, \alpha}^\dagger(\omega)b_{m, \alpha}(\omega) \nonumber\\
    &+ \ket{m, \alpha}\bra{m, \alpha}\int d\omega \sqrt{J_{m, \alpha}(\omega)} (b_{m, \alpha}^\dagger(\omega) + b_{m, \alpha}(\omega)),\label{eq:harmonic_baths_RC}
\end{align}
where $m$ enumerates the different pigments.
The creation (annihilation) of a bath excitation of energy $\hbar\omega$ is $b_{m, \alpha}^\dagger(\omega)$ ($b_{m, \alpha}(\omega)$), and $J_{m, \alpha}(\omega)$ is the environment spectral density, here assumed to be of the Drude-Lorentz form
\begin{align}
    J_{m, \alpha}(\omega) = 2\lambda_{m, \alpha}\frac{\gamma_{m, \alpha}\omega}{\omega^2 + \gamma_{m, \alpha}^2},
\end{align}
where $\gamma_m$ is the cutoff frequency and $\lambda_m$ is the reorganization energy. The values for these parameters have been obtained from Ref.~\citenum{strumpfer_excited_2012} to obtain a good fit with the experimental data for $Q_y$, spanning the range from approximately $720$~nm to $900~$nm. For the $Q_x$ transitions, we have assumed that $\lambda_{m, x}/\lambda_{m, y}= \gamma_{m, x} / \gamma_{m, y} = 1.45$, which reproduces the spectrum well and captures the line broadening due to fast incoherent relaxation from the $Q_x$ into the $Q_y$ state. We also assume disorder of the site energies of the pigments, both for $Q_x$ and $Q_y$, and choose the values from Ref.~\citenum{strumpfer_excited_2012} for both.
As can be seen in Tab.~\ref{tab:OQSParameters}, which lists the noise parameters, the special pair experiences significantly larger static disorder and environmental coupling than the other sites. We speculate that this is probably due to the special pair being physically closer to the surrounding aqueous environment of the RC, leading to higher exposure to charge noise.

A test for the validity of the chosen parameter set is the agreement between the measured and simulated RC absorption spectrum at $T=300~K$. The theoretical prediction is calculated using the equation \cite{ficek_quantum-limit_2017}
\begin{align}
    S_A(\omega) \propto \omega  \left\langle\left\langle\Re\int_0^\infty dt ~ \langle \boldsymbol\mu^\dagger(t)\boldsymbol\mu(0)\rangle e^{i\omega t}\right\rangle\right\rangle,
\end{align}
where $\boldsymbol\mu = \sum_{m, \alpha} \boldsymbol{\mu}^\alpha_m \ket{m, \alpha}\bra{G}$, which is valid under the assumption that at thermal equilibrium the RC is solely in its ground state (see SI~\cite{sm}). Simulations are performed using the Hierarchical Equations of Motion (HEOM) approach \cite{qutip5, tanimura_numerically_2020} with 230 iterations over static disorder, indicated by double brackets $\langle\langle\bullet\rangle\rangle$.  
Due to the large energetic gap between the $Q_x$ and $Q_y$ bands and the relatively small transition dipole moments of the $Q_x$ transition, the mixing between both transition dipoles, that is, the formation of eigenstates being a mixture of both $Q_x$ and $Q_y$ properties, is limited. Thus, the absorption spectrum can in principle be reproduced by calculating the absorption of the $x$- and the $y$-bands separately, neglecting the cross-terms given by $H^{xy}$. 
We show the absorption spectrum, decomposed into the $Q_x$ and $Q_y$ band in the absence of static disorder in Fig.~\ref{fig:fig2} (b). More information on numerical modelling can be found in the SI\cite{sm}. 
As depicted in Fig.~\ref{fig:fig2} (c) we obtain a good agreement between our theoretical model and previously reported experimental data \cite{milano_enhancing_2012, gall_effect_2001}. Discrepancies lie within variations between experimental data sets that can be assigned to the influence of different experimental conditions.

\section{Properties of the functionalizing dye}\label{sec:results:dye_properties}
For the purpose of this study, we consider the organic fluorophore AE, which was used in Ref.~\citenum{milano_enhancing_2012} for RC-functionalization. AE was selected because of its large Stokes shift ($\approx 5000~\textrm{cm}^{-1}$) which leads to large overlap of its emission spectrum with the RC $Q_x$ band, while the overlap between RC emission and absorption spectra with the AE absorption spectrum is minimal. This avoids re-absorption of energy of the RC from the dye and also separates the effect of energy transfer from the dye from direct absorption of excitation laser light by the RC. Therefore, in Ref.~\citenum{milano_enhancing_2012}, sensitization was confirmed by CW-driving the $450~\textrm{nm}$ absorption transition of AE, thereby effectively isolating the effect of energy transfer from AE to the RC on the charge carrier production rate of the RC. 

\begin{figure}
    \centering
    \includegraphics[width=\linewidth]{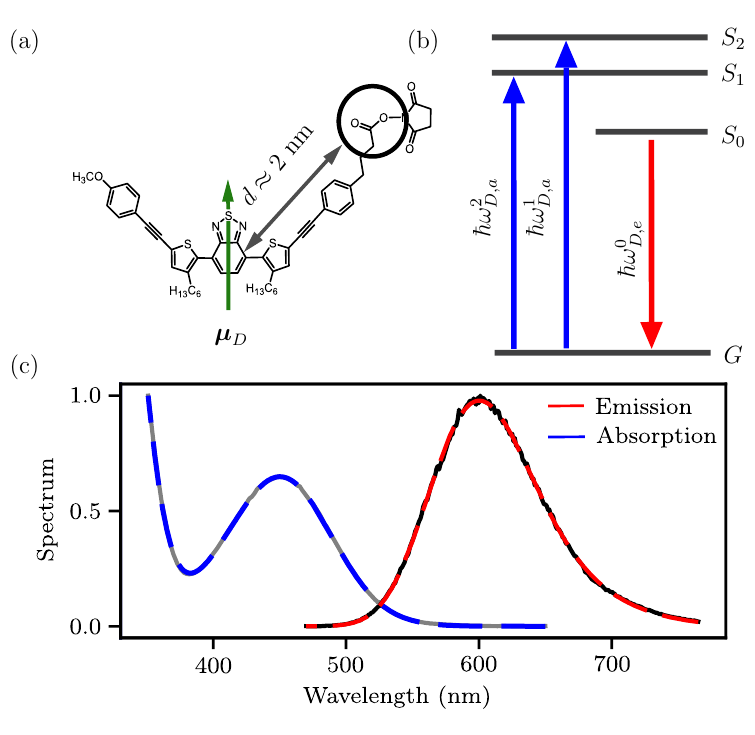}
    \caption{(a) Structure of the AE dye. The orientation of its transition dipole moment and its approximate distance to the group relevant for bioconjugation are shown. (b) Level structure AE, the energies of the states $S_0-S_2$ are reported in Tab.~\ref{tab:AE_parameters}.
    (c) Normalized emission and absorption spectrum of AE, measured data in black and grey, respectively, while the red and blue lines correspond to the numerical model with parameters given in Tab.~\ref{tab:AE_parameters}. }
    \label{fig:fig3}
\end{figure}

The structure of AE, together with energy levels and emission and absorption spectrum is shown in Fig.~\ref{fig:fig3}. The absorption shows two pronounced peaks at approximately $460$~nm and $320$ nm (not shown) and a broad emission peak around$600~$nm. The presence of this exceptionally large Stokes shift, which we quantify to be $\Delta\lambda_\textrm{Stokes} = 152~\textrm{nm}$, together with a discrepancy between the line widths of the emission and absorption spectrum, suggests that the Stokes shift is possibly caused by a conformational change in the molecule that we therefore choose not to capture with a harmonic Hamiltonian model comparable to Eq.~\eqref{eq:harmonic_baths_RC}. Instead, we employ an effective four-level system model (see Fig.~\ref{fig:fig3} (b)) for capturing the two absorption lines of the dye and its single emission line individually, where each level describes either a conformational or an electronic state, each with individual linearly coupled thermal baths with Drude-Lorentz spectral densities and static disorder, obtained via fit (for parameters, see Tab.~\ref{tab:AE_parameters}), see SI\cite{sm}. Note that the specific structure of this model is not relevant as long as the emission line is captured well and the internal relaxation processes are sufficiently fast. Under these conditions, the CW driving the 450 nm absorption line leads to an effective incoherent pumping  of the emitting level with high efficiency. This is because the relevant quantity for the GFRET calculations is only the line shape of the emission spectrum and the transition dipole moment for emission.

We then proceed by analysing the time-correlated single-photon counting (TCSPC) data from Ref.~\citenum{milano_enhancing_2012} that track the intensity decay of AE at 600~nm (see SI \cite{sm}). We find that the data are best captured by a tri-exponential decay with the rates and prefactors given in Tab.~\ref{tab:AE_parameters}. In absence of the RC, the dynamics is dominated by a single state with lifetime $\gamma_1^{-1}\approx 6~$ns, which we identify with the singlet state $S_0$ depicted in Fig.~\ref{fig:fig3} (b). Other contributions making up about $5\%$ of the maximum intensity might be attributed to inter-system crossing (ISC) or parasitic solvent effects, and we remove their influence for the purpose of our study (see SI \cite{sm}). As described in the SI \cite{sm}, we calculate the transition dipole moment for emission from the observed photoluminescence quantum yield of $\Phi_Y = 23\%$ \cite{milano_enhancing_2012} and the dominant lifetime $\gamma_1^{-1}$ and obtain $|\boldsymbol\mu^\textrm{em}_D| = 4.46~$D. For comparison, we obtain a transition dipole moment for absorption of $|\boldsymbol\mu^\textrm{abs}_D| = 14.4~$ by fully integrating the absorption line at 450~nm and using the measured absorbance (see SI \cite{sm}).

After establishing the relevant photophysical properties of the dye, we proceed by considering its attachment to the RC. Lysine residues are standard bioconjugation sites, due to the reactivity and solvent accessibility of their primary amine groups and the well-established chemistry available for amine-selective coupling \cite{milano_enhancing_2012}. The RC contains 22 lysine residues distributed across the L, M, and H subunits. Not all of these residues are accessible for chemical modification: based on their solvent exposure in the crystallographic structure, only 9 lysines are sufficiently exposed to be considered plausible sites for dye conjugation \cite{milano_enhancing_2012}. We restricted our analysis to these residues that are most relevant and used their structural positions relative to the RC cofactors to define the possible dye–RC configurations considered in the model. 
For this, we take into account the volume that can potentially be occupied by a dye molecule. It is restricted by the inner protein scaffold and the surface of the detergent toroid surrounding the protein that is exposed to the polar solvent in which the dye is not soluble. The volume has been identified in Ref.~\citenum{roth_detergent_1989} and is approximated here as the volume between two elliptical cylinders around the symmetry axis of the RC, one defining the edge of the protein scaffold (grey cylinder in Fig.~\ref{fig:figure1}(b)) with major axis of $12.4$~nm and a minor axis of $11.1$~nm, and the other defining the border of the detergent environment (red cylinder) with a major axis of $6.4$~nm and a minor axis of $5.1$ nm. The height of the cylinder is $3.5$~nm.
We then assume that the dye is free to rotate around its attachment site. We compare two cases. In one case, we fully neglect the imposed chemical and geometric constraints and allow all possible dye-RC configurations. Assuming the dipole moment to be situated at a  variable distance between 1.75 nm and 2.25~nm from the attachment site, this defines a thin shell around the lysine position that describes the occupiable volume of the dye dipole. 
Second, we take chemical and geometrical restrictions into account by approximating the molecule as a line with varying length between $3.75$ nm and $4.25$ nm. Then we assume the dye has successfully attached if this line is  contained in the allowed volume, except for the non-conjugated carbon chain close to the attachment site which, following Ref.~\citenum{belviso_crystallographic_2016}, we assume to have a variable length between 0.45 nm and 0.55 nm.
In both cases, we assume for simplicity that the dipole orientation is fully random, due to the flexibility of the bond and the ability of the dye to rotate. 

We explore possible dye-RC configurations for each lysine by drawing $10^5$ random samples of transition dipole positions and possible orientations, as well as dye length. Under the assumption that the dye position and orientation are fixed after attachment, the probability of attachment to a specific lysine can be measured by counting the number of accepted dye configurations, following the acceptance criteria outlined before.

Naturally, imposing no constraints causes a 100\% acceptance probability at each lysine (Fig.~\ref{fig:fig4} (a)). This changes dramatically when realistic constraints are imposed. It can be seen from Fig.~\ref{fig:fig4} (b) that only three lysine positions remain as attachment candidates: L82, L268 and M110, which are on the top of the structure. All other lysines are too far away from the allowed volume such that too much of the molecule would remain in the detergent. This aligns broadly with previous results from crystallographic analysis \cite{belviso_crystallographic_2016}, where these three candidates were also identified. Compared with findings in Ref.~\citenum{milano_enhancing_2012}, which predicts an average of 4 dyes attached to the RC, our model might be placing too tight constraints on the molecule positioning. Instead, a small proportion of dyes might still remain attached to a lysine, even if exposure to the detergent is energetically unfavourable. More rigorous modelling of chemical attachment is a possible avenue for further study, but lies outside the scope of this letter.

\section{Energy transfer}\label{sec:results:energy_transfer}
To determine the efficiency of dye functionalization, we calculate the FRET transfer rate from the dye to the $Q_x$ transitions of the RC. We neglect the $Q_y$ transitions due to their negligible overlap with the AE emission. Because we do not expect interaction between dyes at different lysines due to their large Stokes shift, we calculate the FRET rate individually for each RC-dye pair via the expression \cite{ma_forster_2015, ma_forster_2015-2}
\begin{align}
    k_\textrm{FRET} = 2\Re&\sum_{m_An_A}\sum_{abcd}V_{ab}^{0n_A}V^{0m_A}_{cd}\times \nonumber\\ &\int_0^\infty ds~\left(\underline{\underline{\mathbf{E}}}^D(s)\right)_{ac}\left(\underline{\underline{\mathbf{I}}}_{m_An_A}^A(s)\right)_{db},\label{eq:FRET_rate}
\end{align}
where $a,~b,~c$ and $d$ denote vectorial components $x, y$ and $z$, while the spectral overlap is captured by the emission and absorption correlation functions
\begin{align}
    \mathbf{\underline{\underline{E}}}^D(s) &=  \mathrm{Tr}\left\{ \boldsymbol\mu_{D}(s)\otimes\boldsymbol\mu_{D}^\dagger  \rho_D(0)\right\},\\
     \mathbf{\underline{\underline{I}}}^A_{mn}(s) &= \mathrm{Tr}\left\{ (\boldsymbol\mu^x_{m})^\dagger(s)\otimes\boldsymbol\mu^x_{n}  \rho_A(0)\right\}.
\end{align}
The dipole-dipole coupling between a singular dye (index 0) and a pigment $m_A$ in the RC-complex is captured by $V^{0m_A}_{ab}$, which is derived from the dipole-dipole coupling between the transitions dipole moment of the RC pigment and the transition dipole moment for emission of the dye. As each pigment position is taken into account individually, information about spatial extent of the delocalized eigenstates of the RC is retained and no other approximations beyond the usual weak coupling GFRET approximations\cite{ma_forster_2015, ma_forster_2015-2, sumi_theory_1999} are made. This is necessary due to the close spatial proximity of some of the lysines to the RC pigment complex. A derivation of Eq.~\eqref{eq:FRET_rate} is provided in the SI \cite{sm}.
 
\begin{figure*}
     \centering
     \includegraphics[width=0.8\linewidth]{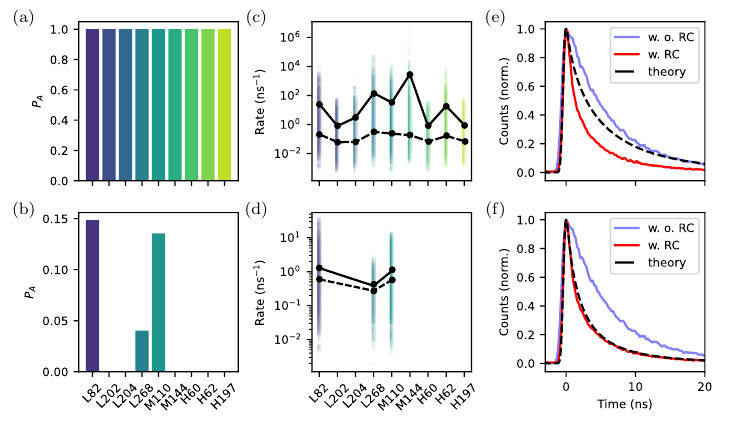}
     \caption{(a) Attachment probabilities ($P_A$) to different lysines without any chemical constraints and (b) with  chemical constraints into account. (c) Energy transfer rate distributions for dyes attached to different lysines under no chemical constraints and (d) with  chemical constraints into account.  Each point represents the realization of a different dye-RC geometry. (e) Emission intensity decay measured via TCSPC at the dye emission wavelength in presence of the RC (red), and in absence of the RC (blue). The black line shows the theory prediction when averaging over intensity decays of multiple realizations without chemical constraints and (f) taking the chemical constraints into account.}
     \label{fig:fig4}
 \end{figure*}

We evaluate Eq.~\eqref{eq:FRET_rate} for 5000 accepted configurations of AE positions and dipole orientation for each lysine that has non-zero attachment probability. As one can see in Figs.~\ref{fig:fig4} (c) and (d) and the SI \cite{sm}, the FRET rates of different realizations can have vastly different values, spanning orders of magnitude. This large spread can be explained by the implicit inverse-sixth power law with the distance arising from the dipole-dipole coupling. Therefore, slight variations in distance between donor and acceptor molecules have a large impact and the rate distributions become skewed. We illustrate this by comparing the mean FRET rate (solid lines) with the median FRET rate (dashed lines). These can differ by several orders of magnitude, with the mean FRET rate being consistently higher due to the impact of a few configurations with very high transfer rates. Therefore, it is important for comparison with experimentally obtained data, like functionalization quantum yield and TCSPC signals, to average these measures over the different configurations, instead of calculating it using the average FRET rate.

We observe the rate distribution to be spread more broadly if the dye positions are not constrained by chemical and geometrical considerations (see Fig.~\ref{fig:fig4} (c) compared to the constrained case (see Fig.~\ref{fig:fig4} (d)). This is because on one hand, such an unconstrained model produces these exceedingly high transfer rate predictions on the femtosecond time scale due to configurations in which dye transition dipole moment is close to a RC pigment, penetrating the protein scaffold surrounding the RC pigments. In addition, the unrestricted model also produces an increased amount of small rates related to configurations in which the dye is far away from the RC pigments, being submerged in the detergent. Thus, while the median of the unconstrained distributions at each lysine is consistently lower compared to the constrained case, its mean rate can exceed its constrained counterpart by two orders of magnitude.

To illustrate the measurable impact of this, we calculate the ensemble-averaged TCSPC decay dynamics of the dye attached to the RC. The intensity of emission at 600~nm, changed by the presence of the RC is calculated via
 \begin{align}
     I_\textrm{TCSPC}(t) = &\sum_{\alpha_L = \substack{\textrm{L82}, \textrm{L268},\\ \textrm{M110}}} p_{A, \alpha_L} \left\langle\left\langle e^{-\left(\gamma_1+k_\textrm{FRET}^{\alpha_L}\right)t}\right\rangle\right\rangle, \label{eq:tcspc_withRC}
\end{align}
where the brackets indicate the average over realizations of dye placement. For better comparison with the experiment, we further convolve these multi-exponential decays with a Gaussian instrument response function with $\sigma_\textrm{IR} = 0.25$~ns. The theoretical predictions are then compared with the experiment in Figs.~\ref{fig:fig4} (e) and (f), neglecting and taking into account realistic binding constraints, respectively. We show the experimental data without the RC as blue lines, experimental data with the RC in red, and then use Eq.~\eqref{eq:tcspc_withRC} for the theory prediction of TCSPC in the presence of the RC. 
We are able to clearly demonstrate that neglecting constraints on the binding geometries leads to incorrect prediction of the TCSPC behaviour, and the effect of attachment to the decay of the dye is underestimated. This is explained by the very fast rates, which contribute dominantly to the mean rate, being completely hidden under the instrument response, such that the slow rates dominate the decay.
In contrast, when the binding is modelled more realistically, the spread of transfer rates is more confined, and we obtain a close match between experiment and theory. Finally, we calculate the efficiency of sensitization by calculating the sensitization quantum yield
\begin{align}
    \Phi &= \sum_{\alpha_L = \substack{\textrm{L82}, \textrm{L268},\\ \textrm{M110}}}p_{\alpha_L}\left\langle\left\langle\frac{k_\textrm{FRET}^{\alpha_L}}{k_\textrm{FRET}^{\alpha_L} + \gamma_1 }\right\rangle\right\rangle= 71.2\%. 
\end{align}
Thus, with the current choice of sensitizing dye, more than two thirds of the energy arriving at the $S_0$ level of AE will reach the RC and is available for charge separation. However, once the emission quantum yield of AE of 23\% \cite{milano_enhancing_2012} is taken into account, we estimate that the overall quantum efficiency of light conversion at 600~nm is maximally around 16\%.  This motivates the search for new possible dyes and bioconjugation sites for enhanced overall efficiency, where our model now allows the assessment of possible candidates prior to conducting experimental investigations.
\section{Discussion}
In this letter, we have presented a rigorous open quantum system model for the reaction center of \textit{R.~sphaeroides} that includes the visible $Q_x$ bands of Bchl \textit{a} and BPheo. Using numerically exact tools, the absorption spectrum was calculated in excellent agreement with the measured spectra. This model was then extended to incorporate the bioconjugation of a suitable dye. For this, we identified possible binding sites for the functionalizing dye and possible geometries of the dye with respect to the RC were found. This information was used in conjunction with GFRET theory to calculate the rate distribution of energy transfer from the dye to the RC.
The large spread of energy transfer rates, even at a single binding site, emphasizes the need of careful engineering to restrict the number of possible dye geometries for the purpose of consistent device-manufacturing. 

Our results pave the way for the rigorous modelling of RC-based bio-artificial hybrid devices, where biological complexes are functionalized by combining them with artificial systems, like engineered dye-molecules. Our model can be used to predict optimal binding sites and desirable photophysical properties of the dye, most prominently its emission energy. 
Specifically, the parametrization of the $Q_x$ bands allows for the description of downward energy transfer from dyes absorbing at wavelengths $\leq 500$~nm, allowing for the enhancement of the effective RC absorption cross-section in the visible and near-UV, while placing the dye absorption in the $Q_y$-band might allow for the reverse process. In principle, this reverse energy transfer can be obtained from this model with numerically-exact tools, for example novel tensor-network based methods \cite{lacroix_tensor_2026}, that allow the accurate calculation of the RC emission spectrum. 
We expect that the current work can be extended to an accurate description of the coupling between $Q_x$ and $Q_y$ transitions \cite{keil_reassessing_2025} and building on recent work \cite{wang_excitonic_2026, tamura_origin_2021, maity_multiscale_2025} for a multi-scale model of the dye-sensitized reaction center including the charge separation steps. In addition, different functionalization mechanisms, for example via binding to cysteines, can be readily explored via the procedure presented in this manuscript. 

In conclusion, the bacterial RC is an exceptional candidate for functionalization as it allows for the conversion between light energy and current via charge separation, which is fundamental to photovoltaic light-harvesting devices and organic LEDs. Furthermore, taking into account the full chromatophore, we speculate that energy transport from the RC to a lasing dye might enable the design of a novel supra-molecular gain medium for bio-derived solar lasing applications \cite{mattiotti_bio-inspired_2021}. 

\section{Acknowledgements}
The authors thank Andrzej Sobolewski for useful calculations of the AE dye geometry and its dipole moment, and Adam Burgess for helpful comments on the manuscript. JW acknowledges the use of the HWU high-performance computing facility (DMOG) and associated support services in the completion of this work. 

This collaboration was enabled by funding from the Scottish Funding Council project code H24001, Quantum ARC.
JW and EMG acknowledge financial support from Horizon Europe Pathfinder Challenge Grant No. 101161312 APACE through Innovate UK Grant No. 10120741. RL and MT acknowledge European Union’s Horizon Europe Research and Innovation Programme under Grant Agreement No. 101161312 APACE. MT acknowledges the PRIN 2022 PNRR project Adaptive Photochemistry, Project Code 20225NSHZ5, funded by the European Union – NextGenerationEU – National Recovery and Resilience Plan (PNRR) – Mission 4 "Education and Research", Component 2, Investment 1.1.
\newpage
\clearpage
\onecolumngrid

\renewcommand{\thesection}{S\arabic{section}} 
\renewcommand{\thesubsection}{S\arabic{section}.\arabic{subsection}}
\renewcommand{\thefigure}{S\arabic{figure}}
\renewcommand{\thetable}{S\arabic{table}}
\renewcommand{\theequation}{S\arabic{equation}}
\renewcommand{\thepage}{S\arabic{page}}
\setcounter{section}{0} \setcounter{subsection}{0}
\setcounter{figure}{0}
\setcounter{table}{0}
\setcounter{equation}{0}
\setcounter{page}{1}

\begin{center}
{\LARGE\textbf{Supporting Information: A theoretical framework for dye-functionalized photosynthetic reaction centers}}
\\\vspace{1cm}
{\large\textbf{J.~Wiercinski, R.~Labarile, M.~Trotta, E.~M.~Gauger}\\\vspace{4cm}
}\textbf{This PDF file includes:}\\
{\color{white} placeholder}\\
Note on the numerical calculation of the absorption spectrum of the RC\\
Derivation of the correlation tensor for GFRET\\
Analysis of the dye lifetime measurements\\
Determination of the transition dipole moments of AE\\
Tables:\\
S1: Identification of pigments\\
S2: Positions and and orientations of the RC transition dipole orientations\\
S3: Parameters for the Hamilton operator of the RC\\
S4: Parameters for the vibrational couplings in the RC\\
S5: Parameters for the AE characterization\\

Figures:\\
S1: Transition dipole moment position of Bacteriopheophytin\\
S2: Static disorder calculations of the RC absorption spectrum\\
S3: Convergence of the RC absorption spectrum with HEOM parameters\\
S4: Analysis of the AE TCSPC data\\
S5: FRET Rate distributions\\
\end{center}
\newpage
\clearpage

\begin{figure}
    \centering
    \includegraphics[width=\linewidth]{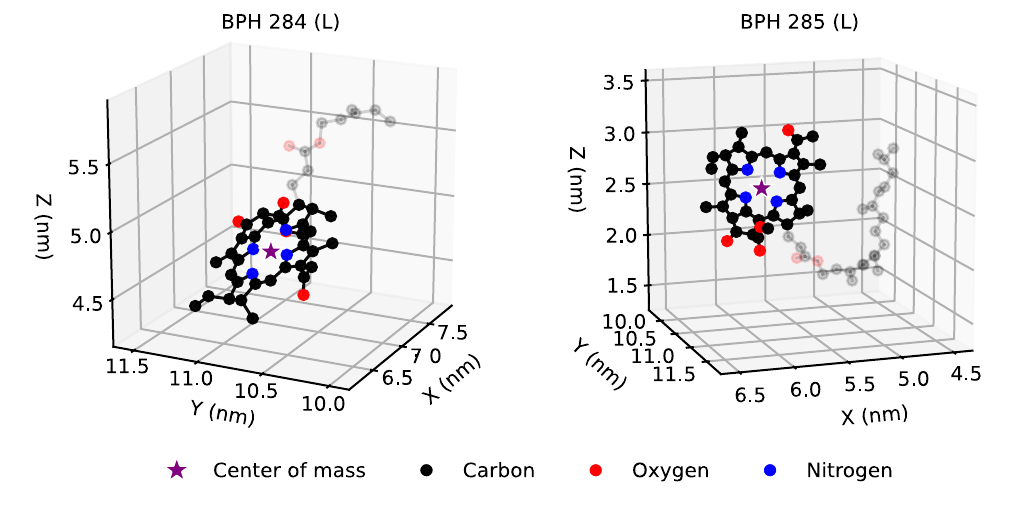}
    \caption{Atoms forming the Bacteriopheopytin (BPheo) pigments in the RC. The solid atoms have been used for calculating the center of mass of the conjugated ring (purple star) that is used for the position of the transition dipole moment.}
    \label{fig:bpheo}
\end{figure}
\section{Numerical calculation of the reaction center absorption spectrum}
As discussed in the main text, we model the reaction center (RC) as a collection of six pigments $m$ with two transition dipole moments $\alpha = x, y$ each, carrying transition dipole moments $\boldsymbol\mu_m^\alpha$. Working within the single-excitation manifold, we introduce the ground state $\ket{G}$, in which none of the pigments is carrying excitation and the states $\ket{m, \alpha}
$, in which the $\alpha-$state of pigment $m$ is excited. In addition, each pigment has two associated vibrational environments, one for each transition, assumed to be non-interacting for simplicity. The reaction center absorption spectrum is then obtained using the equation \cite{ficek_quantum-limit_2017}
\begin{align}
    S_A(\omega) &\propto \omega  \left\langle\left\langle\Re\int_0^\infty dt ~ \textrm{Tr}\left[ \boldsymbol\mu^\dagger(t)\boldsymbol\mu\rho(0)\right]e^{i\omega t}\right\rangle\right\rangle \nonumber\\
    &= \omega  \left\langle\left\langle\Re\sum_{k = x, y, z}\int_0^\infty dt ~ \textrm{Tr}\left[ (\boldsymbol\mu^\dagger)_k(t)(\boldsymbol\mu)_k\rho(0)\right]e^{i\omega t}\right\rangle\right\rangle\label{eq:supp:spectrum},
\end{align}
where $\boldsymbol\mu = \left(\sum_{m, \alpha} \boldsymbol{\mu}^\alpha_m \ket{m, \alpha}\right)\bra{G} + h.c.$, where $h.c.$~denotes the Hermitian conjugate. The ensemble-average over static disorder is indicated by double brackets $\langle\langle\bullet\rangle\rangle$. Given that the pigment excited state energies are significantly larger than the thermal energy, the RC, before absorption of a photon, can be assumed to be in its ground state $\rho(0) = \ket{G}\bra{G}\rho_E$, where $\rho_E$ is the Gibbs state of the vibrational environment. Then, using that the system-environment interaction does not introduce transitions between ground state and the excited state manifold, one can drop the $h.c.$ in the definition of the transition dipole moment.  

\begin{figure}
    \centering
    \includegraphics[width=\linewidth]{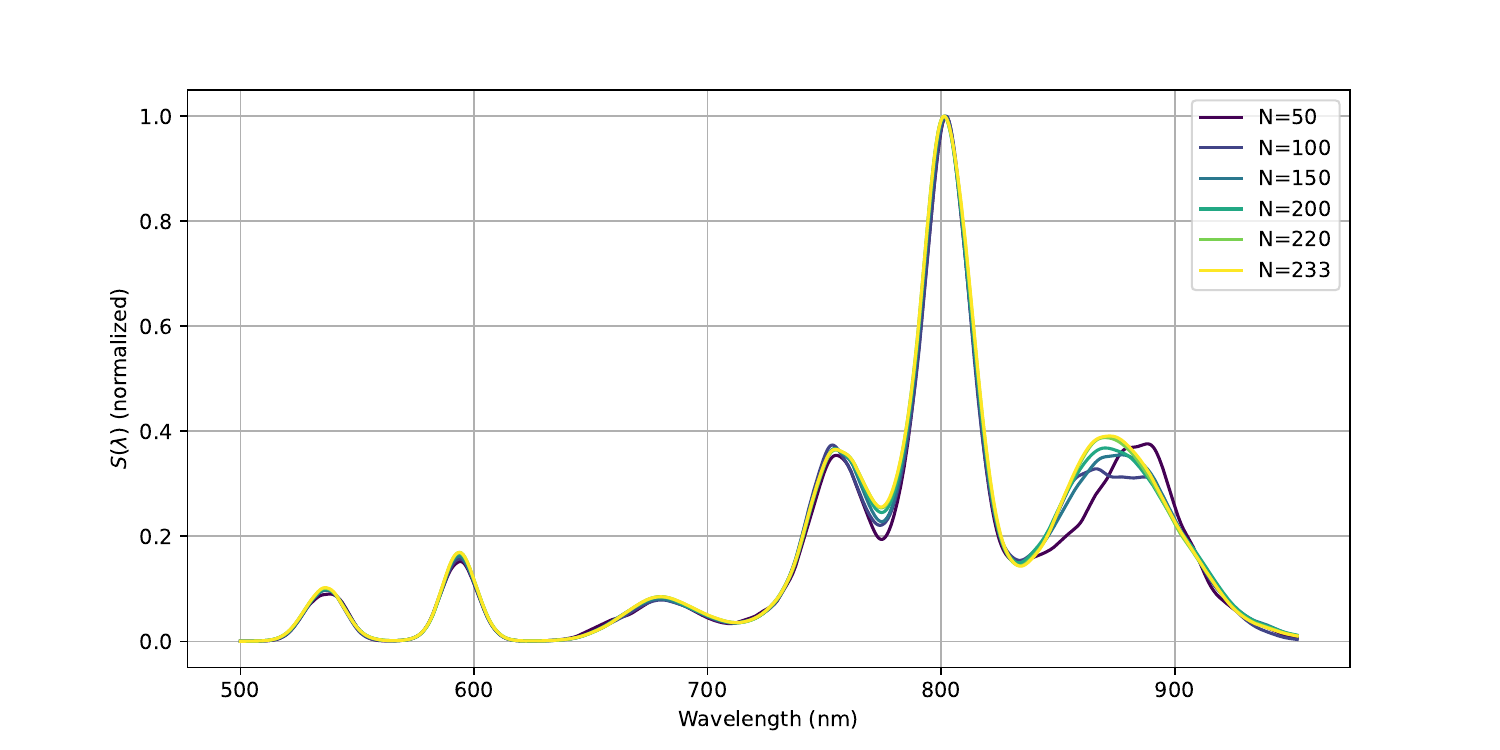}
    \caption{Absorption spectrum of the reaction center averaged over $N$ runs with randomly drawn, normally distributed excitation energies. The centers of the distribution for each site energy is given in Tab.~\ref{tab:ElectronicHamiltonianParameters} and the standard deviations are given in Tab.~\ref{tab:OQSParameters}. }
    \label{fig:AbsSpectrum_disorder_convergence}
\end{figure}

For numerical simulations, we used the QuTiP implementation of the Hierarchical Equations of Motion (HEOM)\cite{qutip5, tanimura_numerically_2020}. To calculate each $k$-component of the two-times correlation function in Eq.~\eqref{eq:supp:spectrum} the simulations are initialized with the initial state $\tilde\rho(t) = (\boldsymbol{\mu})_k\rho(0)$ and evaluate the expectation value of $(\boldsymbol{\mu}^\dagger)_k$ at every time step. Then, the individual components are summed and the Fourier transform is computed.  
To capture disorder, we draw random values for each of the site energies from normal distributions centred around the site energies provided in Tab.~\ref{tab:ElectronicHamiltonianParameters} with standard deviations given in Tab.~\ref{tab:OQSParameters} and average over the resulting absorption spectra. In Fig.~\ref{fig:AbsSpectrum_disorder_convergence}, we present absorption spectra after $50, 100, 150, 200$ and $220$ and $233$ iterations. We find the absorption spectrum to be sufficiently converged after 220 iterations, given the uncertainty of the model and the measurement. 

\begin{figure}
    \centering
    \includegraphics[width=0.5\linewidth]{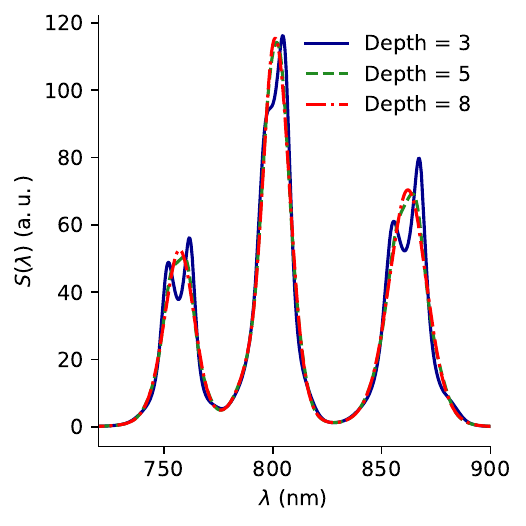}
    \caption{Absorption spectrum of the $Q_y$ band of the Reaction Center at $T=300~$K calculated with the HEOM using $N=1$ Matsubara terms and different depths of the hierarchy. The parameters are given in Tabs.~\ref{tab:ElectronicHamiltonianParameters} and \ref{tab:OQSParameters}.}
    \label{fig:Spectrum_Convergence_Depth8vs5_QYonly}
\end{figure}

We have used $N_M = 1$ Matsubara frequencies for our simulations, which was found to be reasonable for room-temperature spectra in Ref.~\citenum{strumpfer_excited_2012}. Calculating only the $Q_y$ part of the spectrum, we show in Fig.~\ref{fig:Spectrum_Convergence_Depth8vs5_QYonly}, that simulations are converged for a hierarchy depth of 7-8. However, differences disappear already for a hierarchy depth of 5 after the inclusion of static disorder and we use this values for the combined spectrum of $Q_x$ and $Q_y$. 
\section{Derivation of the correlation tensor for GFRET }\label{app:sec:mcfret}
In this section, we provide a derivation of the GFRET rate between a donor and an acceptor aggregate utilizing second-order perturbation theory. 
For this we assume that the donor and acceptor are described by the Hamiltonian
\begin{align}
    H = H_0  + H_{DA}\\
    H_0 = H_D + H_A,
\end{align}
where $H_0$ is the reference Hamiltonian that describes the uncoupled donor and acceptor aggregates, while $H_{DA}$ describes the interaction between donor and acceptor. $H_0$ includes electronic as well as vibrational degrees of freedom. In the present case, the acceptor Hamiltonian $H_A$ would be given by Eqs.~(1-5) in the main text, while the Donor Hamiltonian corresponds to a single two-level system plus its vibrational environment, describing one snesitizing dye. Then, $H_{DA}$ is generated by the dipole-dipole coupling between the dye and the pigments of the reaction center. For the remainder of this derivation, however, we will aim at keeping the derivation as general as possible.

We make the usual Born-Markov approximations to arrive at the standard Redfield equation for the reduced electronic density operator $\bar\rho(t) = \textrm{Tr}_E[\rho(t)]$ in the interaction picture with respect to $H_0$ \cite{breuer_theory_2009} ($\hbar = 1$)
\begin{align}
    \dot{\bar\rho}(t) = -\int_0^tds~\textrm{Tr}_{E}\{[&H_{DA}(t),[H_{DA}(t-s),\rho_D(0)\rho_A(0)]]\}\nonumber\\
    =-\int_0^\infty ds~\textrm{Tr}_{E}\{[&H_{DA}(t)H_{DA}(t-s)\rho_D(0)\rho_A(0)- H_{DA}(t-s)\rho_D(0)\rho_A(0)H_{DA}(t)]+ \mathrm{h.c.}\}~,
\end{align}
where $\rho_D(0)$ and $\rho_A(0)$ are the donor and acceptor density operators, including vibrational degrees of freedom and $\textrm{Tr}_{E}$ indicates the trace over the environmental degrees of freedom. 
Now, we assume that the acceptor is initially unoccupied, and therefore set $\rho_A(0) = \ket{G}\bra{G}\rho_E^A$, where $\rho_E^A$ is the density operator for the environment in its Gibbs state at temperature $T=300$~K. Within the secular approximation, one obtains the FRET rate from the Redfield equation via $k_{FRET}(t) = \mathrm{Tr}[P_A\dot{\bar\rho}(t)]$, where $P_A = \sum_{n} \ket{n}\bra{n}$ and $\ket{n}$ corresponds to the $n$-th dipole of the acceptor aggregate being occupied. The trace now incorporates the system degrees of freedom. This leads to
\begin{align}
    k_\textrm{FRET}(t) = 2\Re\int_0^\infty ds~\textrm{Tr}[P_AH_{DA}(t-s)\rho_D(0)\rho_A(0)H_{DA}(t)].
\end{align}
Now, define $T = H_{DA}P_A$. To proceed, we make use of the cyclic property of the trace. Furthermore, we utilize that the reference Hamiltonian $H_0$ does not change the excitation number nor introduces transitions between donor and acceptor. Thus, if $U(t)$ is the time evolution operator for the reference Hamiltonian, $[U(t), P_A] = 0$. This means that 
\begin{align}
    \textrm{Tr}[P_AH_{DA}(t-s)\rho_D(0)\rho_A(0)H_{DA}(t)] = \textrm{Tr}[H_{DA}(t)U(t-s)P_AH_{DA}U^\dagger(t-s)\rho_D(0)\rho_A(0)].
\end{align}
If the donor is in a thermal state with respect to the unperturbed Hamiltonian, the initial state of both acceptor and donor commutes with $U(t)$ and therefore 
\begin{align}
      k_\textrm{FRET} &= 2\Re\int_0^\infty ds~\textrm{Tr}[H_{DA}(s)T(0)\rho_D(0)\rho_A(0)]\nonumber\\
      &= 2\Re\int_0^\infty ds~\textrm{Tr}[T^\dagger(s) T(0)\rho_D(0)\rho_A(0)].
\end{align}
Note that as a result the FRET rate becomes time-independent.
We will now assume that the donor and acceptor are sufficiently far apart such that they interact via the standard dipole-dipole coupling. We can then define $\boldsymbol\mu_j = \mathbf{d}_{j}|j\rangle\langle G|$, where $\mathbf{d}_{j}$ is the transition dipole moment vector. This leads to 
\begin{align}
    H_{DA} = \frac{1}{4\pi\epsilon_0}\sum_{m_Dn_A} \frac{\mathbf{d}_{m_D}\cdot\mathbf{d}_{n_A} - 3(\mathbf{d}_{m_D}\cdot\hat{\textbf{r}}_{m_Dn_A})(\mathbf{d}_{n_A}\cdot\hat{\textbf{r}}_{m_Dn_A})}{|\textbf{r}_{m_Dn_A}|^3}(\ket{m_D}\bra{n_A} + \ket{n_A}\bra{m_D})
\end{align}
and consequently,
\begin{align}
    T 
    &=\frac{1}{4\pi\epsilon_0}\sum_{m_Dn_A} \frac{\boldsymbol\mu_{m_D}\cdot\boldsymbol\mu^\dagger_{n_A} -3 (\boldsymbol\mu_{m_D}\cdot\hat{\textbf{r}}_{m_Dn_A})(\boldsymbol\mu^\dagger_{n_A}\cdot\hat{\textbf{r}}_{m_Dn_A})}{|\textbf{r}_{m_Dn_A}|^3}. 
\end{align}
By using the dipole-dipole interaction tensor,
\begin{align}
    \left(\mathbf{\underline{\underline{V}}}^{m_Dn_A}\right)_{ab} = \frac{1}{4\pi\epsilon_0}\frac{\delta_{ab} - 3(\hat{\textbf{r}}_{m_Dn_A})_a(\hat{\textbf{r}}_{m_Dn_A})_b}{|{\textbf{r}}_{m_Dn_A}|^3},
\end{align}
this expression can be written as
\begin{align}
    T 
    &= \sum_{m_Dn_A} \left(\boldsymbol\mu_{m_D}\right)^T\mathbf{\underline{\underline{V}}}^{m_Dn_A}\boldsymbol{\mu}^\dagger_{n_A}~.
\end{align}
One can now define the spatial emission and absorption correlation functions \cite{ma_forster_2015-2}
\begin{align}
    \mathbf{\underline{\underline{E}}}^D_{mn}(s) =  \mathrm{Tr}\left\{ \boldsymbol\mu_{m}(s)\otimes\boldsymbol\mu_{n}^\dagger  \rho_D(0)\right\}\\
     \mathbf{\underline{\underline{I}}}^A_{mn}(s) = \mathrm{Tr}\left\{ \boldsymbol\mu_{m}^\dagger(s)\otimes\boldsymbol\mu_{n}  \rho_A(0)\right\}
\end{align}
to express the FRET rate in a concise form \cite{ma_forster_2015}
\begin{align}
    k_\textrm{FRET} 
    &=2\Re \sum_{m_Dn_Ap_Dq_A} \int_0^\infty ds~\mathbf{\underline{\underline{V}}}^{m_Dn_A}  \mathbf{\underline{\underline{E}}}^D_{m_Dp_D}(s)\mathbf{\underline{\underline{V}}}^{p_Dq_A} \mathbf{\underline{\underline{I}}}^A_{n_Aq_A}(s).
\end{align}
This expression fully takes into account the spatial distribution of the RC eigenstates, capturing the interaction between donor and acceptor beyond the dipole approximation (on the level of the supramolecular structure, not the pigments). 

We calculate the absorption correlation tensor $\underline{\underline{\mathbf{I}}}^A_{mn}(s)$ numerically using the HEOM with the same parameters as for the absorption spectrum. However, we neglect static disorder and restrict ourselves to  the $Q_x$ component. The latter is justified given the negligible spectral overlap of the dye emission with the $Q_y$ band of the RC. The absorption tensor consists of $3\times3\times6\times6 = 324$ correlation functions and relies on $3\times6$ runs of the HEOM. This results from one run for each spatial component of the transition dipole moment of each pigment--given that QuTiP allows the evaluation of an arbitrary number of expectation values (every spatial component of the transition dipole moment of each pigment). 

Given its randomly drawn dipole orientation vector $\hat{\boldsymbol d}_D$, the dye emission correlation tensor is calculated via
\begin{align}
    \underline{\underline{\boldsymbol E}}^D_{mn} = (\boldsymbol d)_m(\boldsymbol d)_n \exp\left(\phi_D(t)-i\omega_D t - \frac{\sigma_D^2t^2}{2}\right),
\end{align}
where $\omega_D$ is the dye transition energy for emission and $\sigma_D$ is the inhomogeneous line width broadening (see Tab.~\ref{tab:AE_parameters}). The line shape function $\phi_D(t)$ can be calculated for a Drude-Lorentz spectral density via a Matsubara decomposition and reads ($\hbar=1$)
\begin{align}
    \phi_D(t) = -\frac{2\lambda_D t}{\gamma_D\beta} - \frac{\lambda_D}{\gamma_D}(\cot(\beta\gamma_D/2)-i)(e^{-\gamma_D t}-1) + \sum_{k=1}^\infty \frac{2\lambda\gamma_D}{\gamma_D^2-f_k^2}\frac{2}{\beta f_k}(e^{-f_k t}-1),
\end{align}
where $f_k = 2\pi k\beta^{-1}$ is the $k$-th Matsubara frequency and $\beta_D$. The reorganization energy $\lambda_D$ and cutoff frequency $\gamma_D$ are given in Tab.~\ref{tab:AE_parameters}. 

\section{Analysis of the dye lifetime measurements}
\begin{figure}
    \centering
    \includegraphics[width=\linewidth]{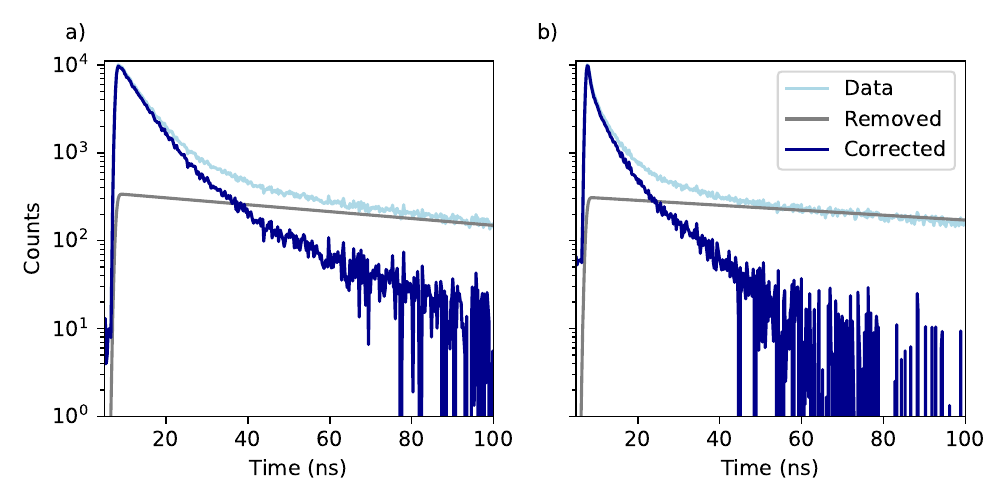}
    \caption{(a) TCSPC data of dye without the reaction center. (b) TCSPC data of dye with the reaction center.}
    \label{fig:supp:ae_lifetimes}
\end{figure}

For our comparison of the calculated FRET rates with the experiment, we use the Time-Correlated-Single-Photon-Counting (TCSPC) data from Ref.~\citenum{milano_enhancing_2012}.
We fit a multi-exponential decay
\begin{align}
    I(t) = \sum_{i=1}^3 a_i \exp(-\gamma_it) 
\end{align}
to the data, excluding the early onset dominated by the instrument response function (IRF). The fitting parameters are listed in Tab.~\ref{tab:AE_parameters}. We also fit a Gaussian to the IRF, obtaining a FWHM of $1.08$~ns. We attribute the second and third contribution, contributing $\approx 7.5\%$ to the maximum signal amplitude, to environment effects, like emission from the solvent and subtract these contributions from the signal for comparison with the theory model. The measured signal, the environment contributions and the corrected signal are shown in Fig.~\ref{fig:supp:ae_lifetimes}. 

\section{Determination of the transition dipole moment of AE}\label{app:sec:dipole_moment_ae}
The transition dipole moment of the functionalising dye can be determined via the molar extinction coefficient, which was determined as \cite{milano_enhancing_2012}
\begin{align}
    \epsilon(\lambda_\textrm{max}) = 13400 \pm 200 ~\textrm{M}^{-1}cm^{-1} 
\end{align}
at position $\lambda_\textrm{max}$ of the absorption peak maximum. Here, M is the molar concentration with unit $[\textrm{M}] = \frac{\textrm{mol}}{l}$.
Divided by the Avogadro number $N_A = 6.022\cdot10^{23}$, this results in the absorption cross section of a single molecule.
Then, the oscillator strength of the molecule can be determined via \cite{10.1039/d4tc03511a}
\begin{align}
    f = \frac{1000\ln(10)m_e c^2\epsilon_0}{N_A\pi e^2}\int_0^\infty \epsilon(\tilde{\nu})d\tilde{\nu}, \label{eq:f_exp}
\end{align}
where $\epsilon(\tilde\nu)$ denotes the extinction coefficient measured in wave numbers. To connect this quantity with the wavelength-dependent extinction coefficient, we can write
\begin{align}
    \int_0^\infty \epsilon(\tilde{\nu})d\tilde{\nu} = \int_0^\infty \epsilon(\lambda) \frac{c}{\lambda^2}d\lambda \label{eq:extinction_integration}
\end{align}
by using $\tilde\nu = \frac{c}{\lambda}$. From microscopic theory, one can also derive that
\begin{align}
    f = \frac{4\pi m_e\nu}{3\hbar e^2}|\mu_{if}|^2 \label{eq:f_theo}
\end{align}
with $\nu = c/\lambda_0$, $\lambda_0$ being the center frequency of the transition.
From fitting a normal distribution to the absorption spectrum, we obtain an estimate for the area of the absorption line and --by extension-- together with \eqref{eq:f_exp} an estimate of the integral in Eq.~\eqref{eq:extinction_integration}, we obtain
\begin{align}
    \boldsymbol\mu_{D}^\textrm{abs} = 14.4~\textrm{D}.
\end{align}
Having derived the transition dipole moment for absorption, we calculate now the transition dipole moment for emission. For this, we assume that the dye AE has a quantum yield of \cite{milano_enhancing_2012}
\begin{align}
    \Phi_Y = \frac{\gamma_\textrm{rad}}{\Gamma}= 23\%.
\end{align}
with $\Gamma = \gamma_\textrm{rad}+\gamma_\textrm{non-rad} = 0.168~\textrm{ns}^{-1}$, which we have obtained as the largest component of the multi-exponential intensity decay of AE. Modelling the solvent as a homogeneous dielectric with refractive index $n \approx 1.4$, the transition dipole moment of emission of AE is obtained:
\begin{align}
    |\boldsymbol\mu^\textrm{em}_\textrm{D}|^2 = \frac{3\epsilon_0\hbar c^3\gamma_\textrm{rad}}{4\omega_0^3} = \frac{3\epsilon_0\hbar c^3\Phi_Y\Gamma}{\omega_0^3} = |4.46~D|^2.
\end{align}
\begin{figure}
    \centering
    \includegraphics[width=\linewidth]{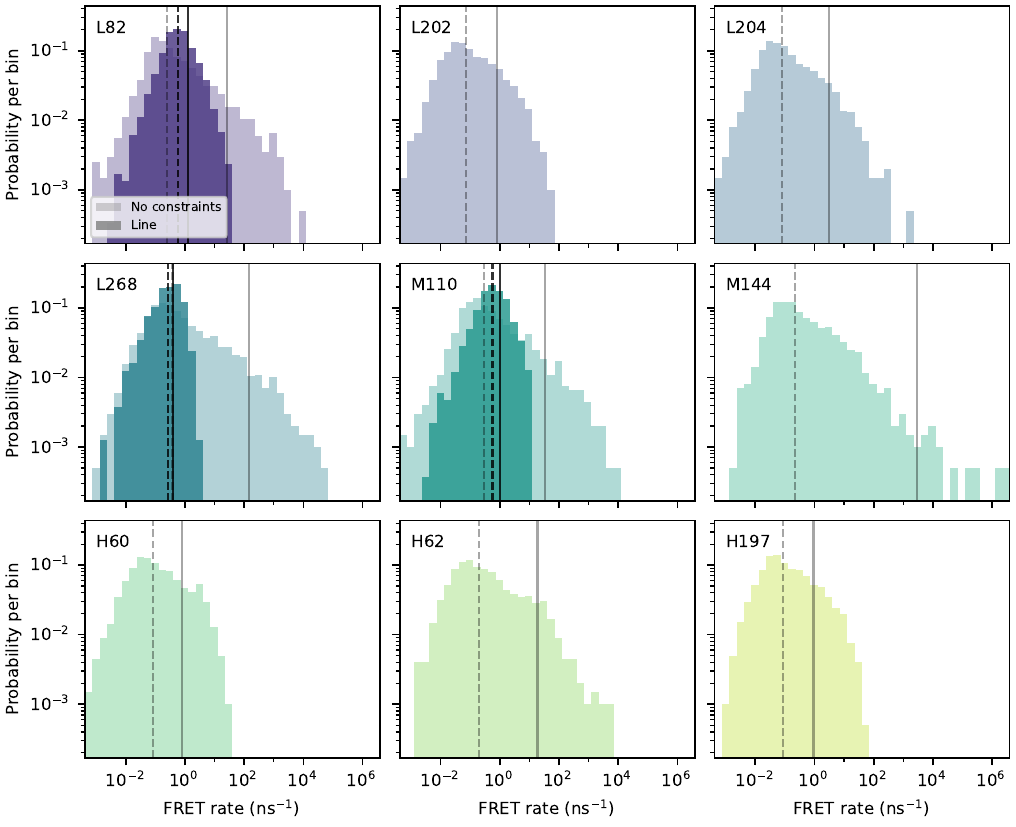}
    \caption{FRET rate distributions of the different lysines for different attachment criteria. The solid and dashed lines correspond to the mean and the meadian of the distributions, respectively. The darker distributions indicate the constrained model, where the molecule is modelled as a line, while the ligher colors indicate the absence of chemical and geometrical constraints. Note that only L82, L268, and M110 are valid attachement sites if constraints are placed. }
    \label{fig:rate_distributions}
\end{figure}
\clearpage
\begin{table}[]
    \centering
    \begin{tabular}{|ccc|c|}
        \hline
        Name & Nmbr. & Branch & Identifier \\\hline
        BCL & 282 & L& $D_L$ \\
        BCL & 283 & L & $B_L$ \\
        BCL & 309 & M & $B_M$ \\
        BCL & 310 & M & $D_M$\\
        BPH & 284 & L & $H_M$ \\
        BPH & 285 & L & $H_L$ \\\hline 
    \end{tabular}
    \caption{Identification of pigments within the PDB entry 1AIJ with their role in the theoretical model.}
    \label{tab:namingconvention_definition}
\end{table}
\begin{table}[]
    \centering
    \begin{tabular}{|c|c|c|c|c|c|c|c|c|c|}
        \hline
          &x (\AA)& y (\AA)& z (\AA) & $d_x^X$ & $d_y^X$ &$d_z^X$ &$d_x^Y$ &$d_y^Y$ &$d_z^Y$ \\\hline
         $P_L$ & 5.34 & 9.72 & 3.95& -0.67&-0.3 &0.67&-0.48&-0.49&-0.73\\
         $B_L$& 4.98 & 10.43 & 3.20& 0.15 & -0.99& -0.02 & -0.06& -0.03& 0.99  \\
         $B_M$& 6.10 & 9.97  & 4.95& -0.83&  0.51&  0.24 & -0.51& -0.5 &-0.7 \\
         $P_M$& 5.27 & 10.29 & 4.45& -0.75& -0.65&  0.13 &-0. & 0.21&  0.98\\
         $H_M$& 1.37 & 4.42 & 3.75  &-0.76 &  0.25& -0.6  &0.44&0.89&-0.16\\
         $H_L$& 1.02 & 3.40 & 3.54  &0.47  & -0.62&  0.63 &0.85&0.1 &-0.51\\
         \hline
    \end{tabular}
    \caption{Positions and transition dipole orientations of the pigments forming the RC. The dipole moments are normalized to one.}
    \label{tab:DipolePositionsOrientations}
\end{table}
\begin{table}[]
    \centering
    \begin{tabular}{|c|cccccc|}  
        \multicolumn{7}{c}{Energies (cm$^{-1}$)} \\ \hline
        & $P_M$ & $P_L$ & $B_M$ & $B_L$ & $H_M$ & $H_L$ \\ \hline 
        $E^y$& 12062 & 11952 & 12530 & 12560 & 13200 & 13170 \\ 
        $E^x$& 14580 & 14480 & 16830 & 16860 & 18700 & 18670 \\\hline
        \multicolumn{7}{c}{Couplings (cm$^{-1}$)} \\ \hline 
        $V_{{P}_M,{P}_L}$ & \multicolumn{6}{c|}{500} \\ 
        $V_{{P}_M,{B}_M}$ & \multicolumn{6}{c|}{-50} \\ 
        $V_{{P}_L,{B}_L}$ & \multicolumn{6}{c|}{-50} \\ 
        $V_{{P}_M,{B}_L}$ & \multicolumn{6}{c|}{-60} \\ 
        $V_{{P}_L,{B}_M}$ & \multicolumn{6}{c|}{-60} \\ 
        $V_{{B}_M,{H}_M}$ & \multicolumn{6}{c|}{130} \\ 
        $V_{{B}_L,{H}_L}$ & \multicolumn{6}{c|}{130} \\ \hline 
    \end{tabular}
    \caption{Parameters for the electronic Hamilton operator. All non-specified couplings are calculated via dipole-dipole coupling according to Eq.~\eqref{eq:dipole-dipole-coupling}. The Couplings between the $Q_x$-transitions are scaled by the relative $Q_x$ dipole strength squared.}
    \label{tab:ElectronicHamiltonianParameters}
\end{table}

\begin{table}[]
    \centering
    \begin{tabular}{|c|c|c|c|c|c|}
            \hline
            & $\lambda^Y_m$ ($\textrm{cm}^{-1}$)& $\gamma^Y_m$ ($\textrm{cm}^{-1}$)& $\lambda^X_m$ ($\textrm{cm}^{-1}$)& $\gamma^X_m$ ($\textrm{cm}^{-1}$)& $\sigma_m$ ($\textrm{cm}^{-1}$)\\\hline
         $P_{M/L}$ &  85 & 52.9 & 123.25 & 76.71 & 380\\
         $B_{M/L}$ & 40 & 52.9 & 58 & 76.71 & 190\\
         $H_{M/L}$  &50& 52.9 & 72.5 & 76.71 & 240\\\hline
    \end{tabular}
    \caption{Spectral density parameters for the RC pigments. The $Q_y$ parameters have been adapted from Ref.~\citenum{strumpfer_excited_2012}. The $Q_x$ parameters are scaled by a factor of 1.45 compared to the $Q_y$ parameters. The static disorder parameter for each pigment $\sigma_m$ is also taken from Ref.~\citenum{strumpfer_excited_2012}. }
    \label{tab:OQSParameters}
\end{table}

\begin{table}[]
    \centering
    \begin{tabular}{|c|c|c|c|c|}
        \multicolumn{5}{c}{Parameters for Spectra}\\
        \hline
         &$\hbar\omega_D$~(cm$^{-1}$)& $\lambda_D$~(cm$^{-1}$) &$\gamma_D$~(cm$^{-1}$) & $\sigma_D$~(cm$^{-1}$)\\\hline
         Emission line ($S_0\to G$)& 18346 & 439.2 & 2654 & 1098\\
         Absorption line 1 ($G\to S_1$)& 20072&  4289& 376.4&416\\
         Absorption line 2 ($G\to S_2$)& 28490& 4289&376.6& 615.6\\\hline
         \multicolumn{5}{c}{Parameters for Lifetime measurements}\\\hline
         $a_1$ (counts)& \multicolumn{4}{c|}{9705}\\
         $a_2$ (counts)& \multicolumn{4}{c|}{541}\\
         $a_3$ (counts)& \multicolumn{4}{c|}{248}\\
         $\gamma_1$~(ns$^{-1}$)&\multicolumn{4}{c|}{ 0.168}\\
         $\gamma_2$~(ns$^{-1}$)&\multicolumn{4}{c|}{ 0.030}\\
         $\gamma_3$~(ns$^{-1}$)&\multicolumn{4}{c|}{ 0.007}\\
         \hline
    \end{tabular}
    \caption{Parameters characterizing the AE dye emission and absorption spectrum and its TCSPC data in absence of the RC.}
    \label{tab:AE_parameters}
\end{table}
\clearpage\bibliography{Paper}

@article{Springer201210.1021/ja207390y,
    author = {Springer, Joseph
W. and Parkes-Loach, Pamela S. and Reddy, Kanumuri Ramesh and Krayer, Michael and Jiao, Jieying and Lee, Gregory M. and Niedzwiedzki, Dariusz M. and Harris, Michelle
A. and Kirmaier, Christine and Bocian, David F. and Lindsey, Jonathan S. and Holten, Dewey and Loach, Paul A.},
    title = {Biohybrid Photosynthetic
Antenna Complexes for Enhanced
Light-Harvesting},
    journal = {Journal of the American Chemical Society},
    volume = {134},
    number = {10},
    pages = {4589-4599},
    year = {2012},
    month = {03},
    issn = {0002-7863},
    doi = {10.1021/ja207390y},
    url = {https://doi.org/10.1021/ja207390y},
    eprint = {https://pubs.acs.org/jacsat/article-pdf/134/10/4589/17225096/ja207390y.pdf},
}

@article{Wang_2013,
author = {Wang, Fuan and Liu, Xiaoqing and Willner, Itamar},
title = {Integration of Photoswitchable Proteins, Photosynthetic Reaction Centers and Semiconductor/Biomolecule Hybrids with Electrode Supports for Optobioelectronic Applications},
journal = {Advanced Materials},
volume = {25},
number = {3},
pages = {349-377},
doi = {https://doi.org/10.1002/adma.201201772},
url = {https://advanced.onlinelibrary.wiley.com/doi/abs/10.1002/adma.201201772},
eprint = {https://advanced.onlinelibrary.wiley.com/doi/pdf/10.1002/adma.201201772},
year = {2013}
}

@article{VERMEGLIO1999435,
title = {The photosynthetic apparatus of Rhodobacter sphaeroides},
journal = {Trends in Microbiology},
volume = {7},
number = {11},
pages = {435-440},
year = {1999},
issn = {0966-842X},
doi = {https://doi.org/10.1016/S0966-842X(99)01625-X},
url = {https://www.sciencedirect.com/science/article/pii/S0966842X9901625X},
author = {Andr\'e Verm\'eglio and Pierre Joliot},
}

@article{Hu1998,
    title = {Architecture and mechanism of the light-harvesting apparatus of purple bacteria},
    journal = {Proceedings of the National Academy of Sciences},
    volume = {95},
    number = {11},
    pages = {5935-5941},
    year = {1998},
    doi = {10.1073/pnas.95.11.5935},
    URL = {https://www.pnas.org/doi/abs/10.1073/pnas.95.11.5935},
    author = {Xiche Hu  and Ana Damjanović  and Thorsten Ritz  and Klaus Schulten },
    eprint = {https://www.pnas.org/doi/pdf/10.1073/pnas.95.11.5935},
    }

@article{Cogdell_Gall_Kohler_2006, 
title={The architecture and function of the light-harvesting apparatus of purple bacteria: from single molecules to in vivo membranes}, 
volume={39}, 
DOI={10.1017/S0033583506004434}, 
number={3}, journal={Quarterly Reviews of Biophysics}, 
author={Cogdell, Richard J. and Gall, Andrew and K\"ohler, J\"urgen},
year={2006}, 
pages={227–324}
}

@article{Berman2000Protein,
  author  = {Berman, Helen M. and Westbrook, John and Feng, Zukang and
             Gilliland, Gary and Bhat, T. N. and Weissig, Helge and
             Shindyalov, Ilya N. and Bourne, Philip E.},
  title   = {The Protein Data Bank},
  journal = {Nucleic Acids Research},
  year    = {2000},
  volume  = {28},
  number  = {1},
  pages   = {235--242},
  doi     = {10.1093/nar/28.1.235}
}

@article{milano_enhancing_2012,
	title = {Enhancing the {Light} {Harvesting} {Capability} of a {Photosynthetic} {Reaction} {Center} by a {Tailored} {Molecular} {Fluorophore}},
	volume = {51},
	issn = {1521-3773},
	url = {https://onlinelibrary.wiley.com/doi/abs/10.1002/anie.201203404},
	doi = {10.1002/anie.201203404},
	number = {44},
	urldate = {2026-07-03},
	journal = {Angewandte Chemie International Edition},
	author = {Milano, Francesco and Tangorra, Rocco Roberto and Hassan Omar, Omar and Ragni, Roberta and Operamolla, Alessandra and Agostiano, Angela and Farinola, Gianluca M. and Trotta, Massimo},
	year = {2012},
	pages = {11019--11023},
}

@article{strumpfer_excited_2012,
	title = {Excited state dynamics in photosynthetic reaction center and light harvesting complex 1},
	volume = {137},
	issn = {0021-9606},
	url = {https://doi.org/10.1063/1.4738953},
	doi = {10.1063/1.4738953},
	number = {6},
	urldate = {2026-04-30},
	journal = {The Journal of Chemical Physics},
	author = {Str\"umpfer, Johan and Schulten, Klaus},
	month = aug,
	year = {2012},
	pages = {065101},
}

@article{sener_structural_2009,
	title = {Structural model and excitonic properties of the dimeric {RC}–{LH1}–{PufX} complex from {Rhodobacter} sphaeroides},
	volume = {357},
	issn = {03010104},
	url = {https://linkinghub.elsevier.com/retrieve/pii/S0301010409000172},
	doi = {10.1016/j.chemphys.2009.01.003},
	number = {1-3},
	urldate = {2026-07-01},
	journal = {Chemical Physics},
	author = {Şener, Melih and Hsin, Jen and Trabuco, Leonardo G. and Villa, Elizabeth and Qian, Pu and Hunter, C. Neil and Schulten, Klaus},
	month = feb,
	year = {2009},
	pages = {188--197},
}

@article{baghbanzadeh_distinguishing_2016,
	title = {Distinguishing the roles of energy funnelling and delocalization in photosynthetic light harvesting},
	volume = {18},
	url = {https://pubs.rsc.org/en/content/articlelanding/2016/cp/c6cp00104a},
	doi = {10.1039/C6CP00104A},
	number = {10},
	urldate = {2025-11-11},
	journal = {Physical Chemistry Chemical Physics},
	author = {Baghbanzadeh, Sima and Kassal, Ivan},
	year = {2016},
	note = {Publisher: Royal Society of Chemistry},
	pages = {7459--7467},
}

@article{anda_q_2019,
	title = {Q$_{\textrm{ \textit{y} }}$ and {Q}$_{\textrm{ \textit{x} }}$ {Absorption} {Bands} for {Bacteriochlorophyll} a {Molecules} from {LH2} and {LH3}},
	volume = {123},
	copyright = {https://doi.org/10.15223/policy-029},
	issn = {1089-5639, 1520-5215},
	url = {https://pubs.acs.org/doi/10.1021/acs.jpca.9b02877},
	doi = {10.1021/acs.jpca.9b02877},
	number = {25},
	urldate = {2026-07-03},
	journal = {The Journal of Physical Chemistry A},
	author = {Anda, André and Hansen, Thorsten and De Vico, Luca},
	month = jun,
	year = {2019},
	pages = {5283--5292},
}

@article{reimers_assignment_2013,
	title = {Assignment of the {Q}-{Bands} of the {Chlorophylls}: {Coherence} {Loss} via {Qx} - {Qy} {Mixing}},
	volume = {3},
	copyright = {2013 The Author(s)},
	issn = {2045-2322},
	url = {https://www.nature.com/articles/srep02761},
	doi = {10.1038/srep02761},
	number = {1},
	urldate = {2026-07-06},
	journal = {Scientific Reports},
	author = {Reimers, Jeffrey R. and Cai, Zheng-Li and Kobayashi, Rika and Rätsep, Margus and Freiberg, Arvi and Krausz, Elmars},
	month = sep,
	year = {2013},
	pages = {2761},
}

@article{seibt_signatures_2023,
	title = {Signatures of intramolecular vibrational and vibronic {$Q_x$}--{$Q_y$} coupling effects in absorption and {CD} spectra of chlorophyll dimers},
	volume = {156},
	issn = {0166-8595, 1573-5079},
	url = {https://link.springer.com/10.1007/s11120-022-00946-3},
	doi = {10.1007/s11120-022-00946-3},
	number = {1},
	urldate = {2026-07-06},
	journal = {Photosynthesis Research},
	author = {Seibt, Joachim and Lindorfer, Dominik and Renger, Thomas},
	month = apr,
	year = {2023},
	pages = {19--37},
}

@article {gall_effect_2001,
	Title = {Effect of high pressure on the photochemical reaction center from Rhodobacter sphaeroides R26.1},
	Author = {Gall, A and Ellervee, A and Bellissent-Funel, MC and Robert, B and Freiberg, A},
	DOI = {10.1016/s0006-3495(01)76121-8},
	Number = {3},
	Volume = {80},
	Month = {March},
	Year = {2001},
	Journal = {Biophysical journal},
	ISSN = {0006-3495},
	Pages = {1487—1497},
}

@misc{qutip5,
  title = {QuTiP 5: The Quantum Toolbox in {Python}},
  author = {
    Lambert, Neill and Gigu{`e}re, Eric and Menczel, Paul and Li, Boxi and
    Hopf, Patrick and Su{'a}rez, Gerardo and Gali, Marc and Lishman, Jake and
    Gadhvi, Rushiraj and Agarwal, Rochisha and Galicia, Asier and Shammah, Nathan and
    Nation, Paul and Johansson, J. R. and Ahmed, Shahnawaz and Cross, Simon and
    Pitchford, Alexander and Nori, Franco
  },
  journal = {Physics Reports},
  volume = {1153},
  pages = {1-62},
  year = {2026},
  issn = {0370-1573},
  doi = {10.1016/j.physrep.2025.10.001},
  url = {https://www.sciencedirect.com/science/article/pii/S0370157325002704},
}

@book{ficek_quantum-limit_2017,
	address = {New York, NY},
	series = {Springer {Series} in {Optical} {Sciences}},
	title = {Quantum-{Limit} {Spectroscopy}},
	volume = {200},
	copyright = {http://www.springer.com/tdm},
	isbn = {978-1-4939-3738-7 978-1-4939-3740-0},
	url = {http://link.springer.com/10.1007/978-1-4939-3740-0},
	urldate = {2024-09-20},
	publisher = {Springer New York},
	author = {Ficek, Zbigniew and Tana\'s, Ryszard},
	year = {2017},
	doi = {10.1007/978-1-4939-3740-0},
}

@book{breuer_theory_2009,
	address = {Oxford},
	edition = {1. publ. in paperback, [Nachdr.]},
	title = {The theory of open quantum systems},
	isbn = {978-0-19-852063-4 978-0-19-921390-0},
	publisher = {Clarendon Press},
	author = {Breuer, Heinz-Peter and Petruccione, Francesco},
	year = {2009},
}

@article{10.1039/d4tc03511a,
    author = {Wu, Xia and Xie, Xiaoyu and Troisi, Alessandro},
    title = {Calibration of several first excited state properties for organic molecules through systematic comparison of TDDFT with experimental spectra},
    journal = {Journal of Materials Chemistry C},
    volume = {12},
    number = {46},
    pages = {18886-18892},
    year = {2024},
    month = {12},
    issn = {2050-7526},
    doi = {10.1039/d4tc03511a},
    url = {https://doi.org/10.1039/d4tc03511a},
}

@article{ma_forster_2015,
	title = {Förster resonance energy transfer, absorption and emission spectra in multichromophoric systems. {I}. {Full} cumulant expansions and system-bath entanglement},
	volume = {142},
	issn = {0021-9606, 1089-7690},
	url = {https://pubs.aip.org/jcp/article/142/9/094106/940042/Forster-resonance-energy-transfer-absorption-and},
	doi = {10.1063/1.4908599},
	number = {9},
	urldate = {2025-08-14},
	journal = {The Journal of Chemical Physics},
	author = {Ma, Jian and Cao, Jianshu},
	month = mar,
	year = {2015},
	pages = {094106},
}

@article{sumi_theory_1999,
	title = {Theory on {Rates} of {Excitation}-{Energy} {Transfer} between {Molecular} {Aggregates} through {Distributed} {Transition} {Dipoles} with {Application} to the {Antenna} {System} in {Bacterial} {Photosynthesis}},
	volume = {103},
	issn = {1520-6106},
	url = {https://doi.org/10.1021/jp983477u},
	doi = {10.1021/jp983477u},
	number = {1},
	urldate = {2026-02-26},
	journal = {The Journal of Physical Chemistry B},
	author = {Sumi, Hitoshi},
	month = jan,
	year = {1999},
	pages = {252--260},
	}

@article{kulkarni_theory_2025,
	title = {Theory of photosynthetic membrane influence on {B800}-{B850} energy transfer in the {LH2} complex},
	volume = {124},
	issn = {0006-3495, 1542-0086},
	url = {https://www.cell.com/biophysj/abstract/S0006-3495(25)00024-4},
	doi = {10.1016/j.bpj.2025.01.011},
	number = {5},
	urldate = {2026-02-23},
	journal = {Biophysical Journal},
	author = {Kulkarni, Chawntell and Gestsson, Hallmann \'Oskar and Cupellini, Lorenzo and Mennucci, Benedetta and Olaya-Castro, Alexandra},
	month = mar,
	year = {2025},
	pmid = {39849841},
	pages = {722--739},
}

@article{ritz_kinetics_2001,
	title = {Kinetics of {Excitation} {Migration} and {Trapping} in the {Photosynthetic} {Unit} of {Purple} {Bacteria}},
	volume = {105},
	issn = {1520-6106},
	url = {https://doi.org/10.1021/jp011032r},
	doi = {10.1021/jp011032r},
	number = {34},
	urldate = {2025-04-14},
	journal = {The Journal of Physical Chemistry B},
	author = {Ritz, Thorsten and Park, Sanghyun and Schulten, Klaus},
	month = aug,
	year = {2001},
	pages = {8259--8267},
	}

@article{kundu_tight_2022,
	title = {Tight inner ring architecture and quantum motion of nuclei enable efficient energy transfer in bacterial light harvesting},
	volume = {8},
	url = {https://www.science.org/doi/10.1126/sciadv.add0023},
	number = {43},
	urldate = {2022-11-03},
	journal = {Science Advances},
	author = {Kundu, Sohang and Dani, Reshmi and Makri, Nancy},
	month = oct,
	year = {2022},
	doi = {10.1126/sciadv.add0023},
	note = {Number: 43},
}

@article{brown_light_2019,
	title = {Light {Harvesting} with {Guide}-{Slide} {Superabsorbing} {Condensed}-{Matter} {Nanostructures}},
	copyright = {Copyright © 2019 American Chemical Society},
	url = {https://pubs.acs.org/doi/abs/10.1021/acs.jpclett.9b01349},
	doi = {10.1021/acs.jpclett.9b01349},
	urldate = {2021-02-16},
	journal = {The Journal of Physical Chemistry Letters},
	author = {Brown, W. M. and Gauger, E. M.},
	month = jun,
	year = {2019},
}

@article{werren_light_2023,
	title = {Light {Harvesting} {Enhanced} by {Quantum} {Ratchet} {States}},
	volume = {2},
	url = {https://link.aps.org/doi/10.1103/PRXEnergy.2.013002},
	doi = {10.1103/PRXEnergy.2.013002},
	number = {1},
	journal = {PRX Energy},
	author = {Werren, Nicholas and Brown, Will and Gauger, Erik M.},
	month = feb,
	year = {2023},
	pages = {013002},
}

@article{mattiotti_bio-inspired_2021,
	title = {Bio-inspired natural sunlight-pumped lasers},
	volume = {23},
	issn = {1367-2630},
	url = {https://dx.doi.org/10.1088/1367-2630/ac2852},
	doi = {10.1088/1367-2630/ac2852},
	number = {10},
	urldate = {2023-07-31},
	journal = {New Journal of Physics},
	author = {Mattiotti, Francesco and Brown, William M. and Piovella, Nicola and Olivares, Stefano and Gauger, Erik M. and Celardo, G. Luca},
	month = oct,
	year = {2021},
	pages = {103015},
}

@article{higgins_superabsorption_2014,
	title = {Superabsorption of light via quantum engineering},
	volume = {5},
	copyright = {2014 The Author(s)},
	issn = {2041-1723},
	url = {https://www.nature.com/articles/ncomms5705},
	doi = {10.1038/ncomms5705},
	number = {1},
	urldate = {2022-01-13},
	journal = {Nature Communications},
	author = {Higgins, K. D. B. and Benjamin, S. C. and Stace, T. M. and Milburn, G. J. and Lovett, B. W. and Gauger, E. M.},
	month = aug,
	year = {2014},
	note = {Number: 1},
	pages = {4705},
}

@article{burgess_engineering_2025,
	title = {Engineering {Dipole}-{Dipole} {Couplings} for {Enhanced} {Cooperative} {Light}-{Matter} {Interactions}},
	volume = {134},
	url = {https://link.aps.org/doi/10.1103/PhysRevLett.134.113602},
	doi = {10.1103/PhysRevLett.134.113602},
	number = {11},
	urldate = {2025-11-25},
	journal = {Physical Review Letters},
	author = {Burgess, Adam and Waller, Madeline C. and Gauger, Erik M. and Bennett, Robert},
	month = mar,
	year = {2025},
	note = {Publisher: American Physical Society},
	pages = {113602},
}

@article{10.1021/acs.jpclett.5c02108,
    author = {Trepl, Thomas and Schelter, Ingo and K\"ummel, Stephan},
    title = {Time-Resolved
Ultrafast Excitation Dynamics in the
B850 Light-Harvesting Antenna from Density Functional Theory},
    journal = {The Journal of Physical Chemistry Letters},
    volume = {16},
    number = {42},
    pages = {10891-10898},
    year = {2025},
    month = {10},
    issn = {1948-7185},
    doi = {10.1021/acs.jpclett.5c02108},
    url = {https://doi.org/10.1021/acs.jpclett.5c02108},
}

@article{tanimura_numerically_2020,
	title = {Numerically 'exact' approach to open quantum dynamics: {The} hierarchical equations of motion ({HEOM})},
	volume = {153},
	issn = {0021-9606},
	url = {https://doi.org/10.1063/5.0011599},
	doi = {10.1063/5.0011599},
	number = {2},
	journal = {The Journal of Chemical Physics},
	author = {Tanimura, Yoshitaka},
	month = jul,
	year = {2020},
	pages = {020901},
}

@misc{lacroix_tensor_2026,
	title = {Tensor network methods for non-perturbative dynamics of open quantum systems},
	url = {http://arxiv.org/abs/2608.09850},
	doi = {10.48550/arXiv.2608.09850},
	urldate = {2026-09-21},
	publisher = {arXiv},
	author = {Lacroix, Thibaut and Burgess, Adam and Lorenzoni, Nicola and Wiercinski, Julian and Damezin, Kian and Lim, James and Tamascelli, Dario and Chin, Alex W. and Cygorek, Moritz and Lovett, Brendon W. and Keeling, Jonathan and Huelga, Susana F. and Plenio, Martin B. and Gauger, Erik M.},
	month = aug,
	year = {2026},
	note = {arXiv:2608.09850 [quant-ph]},
}

@misc{sm,
  author = {Wiercinski, Julian and Labarile, Rossella and Trotta, Massimo and Gauger, Erik M.},
  title  = {Supporting Information for ``A Theoretical Model for Dye-Functionalization of Bacterial Reaction Centers''},
  year   = {2026},
  note   = {Supporting Information}
}

@article{belviso_crystallographic_2016,
	title = {Crystallographic analysis of the photosynthetic reaction center from {Rhodobacter} sphaeroides bioconjugated with an artificial antenna},
	volume = {1},
	issn = {2059-8521},
	url = {https://doi.org/10.1557/adv.2016.10},
	doi = {10.1557/adv.2016.10},
	number = {57},
	urldate = {2026-10-29},
	journal = {MRS Advances},
	author = {Belviso, Benny Danilo and Tangorra, Rocco Roberto and Milano, Francesco and Hassan Omar, Omar and la Gatta, Simona and Ragni, Roberta and Agostiano, Angela and Farinola, Gianluca M. and Caliandro, Rocco and Trotta, Massimo},
	month = nov,
	year = {2016},
	pages = {3789--3800},
}

@article{roth_detergent_1989,
	title = {Detergent structure in crystals of a bacterial photosynthetic reaction centre},
	volume = {340},
	issn = {1476-4687},
	url = {https://doi.org/10.1038/340659a0},
	doi = {10.1038/340659a0},
	number = {6235},
	journal = {Nature},
	author = {Roth, M. and Lewit-Bentley, A. and Michel, H. and Deisenhofer, J. and Huber, R. and Oesterhelt, D.},
	month = aug,
	year = {1989},
	pages = {659--662},
}

@article{oviedo_transition_2011,
	title = {Transition {Dipole} {Moments} of the {Qy} {Band} in {Photosynthetic} {Pigments}},
	volume = {115},
	issn = {1089-5639},
	url = {https://doi.org/10.1021/jp203826q},
	doi = {10.1021/jp203826q},
	number = {44},
	urldate = {2026-11-11},
	journal = {The Journal of Physical Chemistry A},
	author = {Oviedo, M. Belén and Sánchez, Cristián G.},
	month = nov,
	year = {2011},
	pages = {12280--12285},
}

@article{10.1063/1.5040898,
    author = {Wertnik, Melina and Chin, Alex and Nori, Franco and Lambert, Neill},
    title = {Optimizing co-operative multi-environment dynamics in a dark-state-enhanced photosynthetic heat engine},
    journal = {The Journal of Chemical Physics},
    volume = {149},
    number = {8},
    pages = {084112},
    year = {2018},
    month = {08},
    issn = {0021-9606},
    doi = {10.1063/1.5040898},
    url = {https://doi.org/10.1063/1.5040898},
}

@article{10.1063/1.4932307,
    author = {Killoran, N. and Huelga, S. F. and Plenio, M. B.},
    title = {Enhancing light-harvesting power with coherent vibrational interactions: A quantum heat engine picture},
    journal = {The Journal of Chemical Physics},
    volume = {143},
    number = {15},
    pages = {155102},
    year = {2015},
    month = {10},
    issn = {0021-9606},
    doi = {10.1063/1.4932307},
    url = {https://doi.org/10.1063/1.4932307},
 }

@article{10.1063/1.5009903,
    author = {Hu, Zixuan and Engel, Gregory S. and Alharbi, Fahhad H. and Kais, Sabre},
    title = {Dark states and delocalization: Competing effects of quantum coherence on the efficiency of light harvesting systems},
    journal = {The Journal of Chemical Physics},
    volume = {148},
    number = {6},
    pages = {064304},
    year = {2018},
    month = {02},
    issn = {0021-9606},
    doi = {10.1063/1.5009903},
    url = {https://doi.org/10.1063/1.5009903},
}

@article{lim_vibronic_2015,
	title = {Vibronic origin of long-lived coherence in an artificial molecular light harvester},
	volume = {6},
	copyright = {2015 The Author(s)},
	issn = {2041-1723},
	url = {https://www.nature.com/articles/ncomms8755},
	doi = {10.1038/ncomms8755},
	number = {1},
	urldate = {2026-11-13},
	journal = {Nature Communications},
	author = {Lim, James and Paleček, David and Caycedo-Soler, Felipe and Lincoln, Craig N. and Prior, Javier and von Berlepsch, Hans and Huelga, Susana F. and Plenio, Martin B. and Zigmantas, Donatas and Hauer, J\"urgen},
	month = jul,
	year = {2015},
	note = {Publisher: Nature Publishing Group},
	pages = {7755},
}

@article{https://doi.org/10.1002/anie.201003067,
author = {Nabiev, Igor and Rakovich, Aliaksandra and Sukhanova, Alyona and Lukashev, Evgeniy and Zagidullin, Vadim and Pachenko, Vladimir and Rakovich, Yury P. and Donegan, John F. and Rubin, Andrei B. and Govorov, Alexander O.},
title = {Fluorescent Quantum Dots as Artificial Antennas for Enhanced Light Harvesting and Energy Transfer to Photosynthetic Reaction Centers},
journal = {Angewandte Chemie International Edition},
volume = {49},
number = {40},
pages = {7217-7221},
doi = {https://doi.org/10.1002/anie.201003067},
url = {https://onlinelibrary.wiley.com/doi/abs/10.1002/anie.201003067},
eprint = {https://onlinelibrary.wiley.com/doi/pdf/10.1002/anie.201003067},
year = {2010}
}

@article{keil_reassessing_2025,
	title = {Reassessing the role and lifetime of {Qx} in the energy transfer dynamics of chlorophyll a},
	volume = {16},
	issn = {2041-6520},
	url = {https://doi.org/10.1039/d4sc06441k},
	doi = {10.1039/d4sc06441k},
	number = {4},
	urldate = {2026-11-13},
	journal = {Chemical Science},
	author = {Keil, Erika and Kumar, Ajeet and B\"auml, Lena and Reiter, Sebastian and Thyrhaug, Erling and Moser, Simone and Duffy, Christopher D. P. and de Vivie-Riedle, Regina and Hauer, J\"urgen},
	month = jan,
	year = {2025},
	pages = {1684--1695},
}

@article{operamolla_garnishing_2015,
	title = {“{Garnishing}” the photosynthetic bacterial reaction center for bioelectronics},
	volume = {3},
	issn = {2050-7526, 2050-7534},
	url = {https://xlink.rsc.org/?DOI=C5TC00775E},
	doi = {10.1039/C5TC00775E},
	number = {25},
	urldate = {2026-06-23},
	journal = {Journal of Materials Chemistry C},
	author = {Operamolla, Alessandra and Ragni, Roberta and Milano, Francesco and Roberto Tangorra, R. and Antonucci, Alessandra and Agostiano, Angela and Trotta, Massimo and Farinola, Gianluca},
	year = {2015},
	pages = {6471--6478},
}

@article{engel_evidence_2007,
	title = {Evidence for wavelike energy transfer through quantum coherence in photosynthetic systems},
	volume = {446},
	copyright = {2007 Springer Nature Limited},
	issn = {1476-4687},
	url = {https://www.nature.com/articles/nature05678},
	doi = {10.1038/nature05678},
	number = {7137},
	urldate = {2026-09-21},
	journal = {Nature},
	author = {Engel, Gregory S. and Calhoun, Tessa R. and Read, Elizabeth L. and Ahn, Tae-Kyu and Mančal, Tomáš and Cheng, Yuan-Chung and Blankenship, Robert E. and Fleming, Graham R.},
	month = apr,
	year = {2007},
	pages = {782--786},
}

@article{jordanides_electronic_2004,
	title = {Electronic {Couplings} and {Energy} {Transfer} {Dynamics} in the {Oxidized} {Primary} {Electron} {Donor} of the {Bacterial} {Reaction} {Center}},
	volume = {108},
	issn = {1520-6106, 1520-5207},
	url = {https://pubs.acs.org/doi/10.1021/jp036516x},
	doi = {10.1021/jp036516x},
	number = {5},
	urldate = {2026-04-30},
	journal = {The Journal of Physical Chemistry B},
	author = {Jordanides, Xanthipe J. and Scholes, Gregory D. and Shapley, Warwick A. and Reimers, Jeffrey R. and Fleming, Graham R.},
	month = feb,
	year = {2004},
	pages = {1753--1765},
}

@article{van_brederode_multiple_1999,
	title = {Multiple pathways for ultrafast transduction of light energy in the photosynthetic reaction center of \textit{{Rhodobacter} sphaeroides}},
	volume = {96},
	issn = {0027-8424, 1091-6490},
	url = {https://pnas.org/doi/full/10.1073/pnas.96.5.2054},
	doi = {10.1073/pnas.96.5.2054},
	number = {5},
	urldate = {2025-11-11},
	journal = {Proceedings of the National Academy of Sciences},
	author = {Van Brederode, Marion E. and Van Mourik, Frank and Van Stokkum, Ivo H. M. and Jones, Michael R. and Van Grondelle, Rienk},
	month = mar,
	year = {1999},
	pages = {2054--2059},
}

@article{raszewski_light_2008,
	title = {Light {Harvesting} in {Photosystem} {II} {Core} {Complexes} {Is} {Limited} by the {Transfer} to the {Trap}: {Can} the {Core} {Complex} {Turn} into a {Photoprotective} {Mode}?},
	volume = {130},
	issn = {0002-7863, 1520-5126},
	shorttitle = {Light {Harvesting} in {Photosystem} {II} {Core} {Complexes} {Is} {Limited} by the {Transfer} to the {Trap}},
	url = {https://pubs.acs.org/doi/10.1021/ja7099826},
	doi = {10.1021/ja7099826},
	number = {13},
	urldate = {2025-07-24},
	journal = {Journal of the American Chemical Society},
	author = {Raszewski, Grzegorz and Renger, Thomas},
	month = apr,
	year = {2008},
	pages = {4431--4446},
}

@article{doi:10.1021/jp963777g,
author = {Hu, Xiche and Ritz, Thorsten and Damjanović, Ana and Schulten, Klaus},
title = {Pigment Organization and Transfer of Electronic Excitation in the Photosynthetic Unit of Purple Bacteria},
journal = {The Journal of Physical Chemistry B},
volume = {101},
number = {19},
pages = {3854-3871},
year = {1997},
doi = {10.1021/jp963777g},
URL = { https://doi.org/10.1021/jp963777g},
eprint = {https://doi.org/10.1021/jp963777g}
}

@article{ma_forster_2015-2,
	title = {Förster resonance energy transfer, absorption and emission spectra in multichromophoric systems. {II}. {Hybrid} cumulant expansion},
	volume = {142},
	issn = {0021-9606},
	url = {https://doi.org/10.1063/1.4908600},
	doi = {10.1063/1.4908600},
	number = {9},
	urldate = {2026-01-23},
	journal = {The Journal of Chemical Physics},
	author = {Ma, Jian and Moix, Jeremy and Cao, Jianshu},
	month = mar,
	year = {2015},
	pages = {094107},
}

@article{wang_excitonic_2026,
	title = {Excitonic {Structure} and {Primary} {Charge} {Separation} in {Purple} {Bacterial} and {Heliobacterial} {Reaction} {Centers}},
	volume = {15},
	issn = {2223-7747},
	url = {https://pmc.ncbi.nlm.nih.gov/articles/PMC13610645/},
	doi = {10.3390/plants15182837},
	number = {18},
	urldate = {2026-12-01},
	journal = {Plants},
	author = {Wang, Chenhui and Song, Yin},
	month = sep,
	year = {2026},
	pmid = {42796869},
	pmcid = {PMC13610645},
	pages = {2837},
}

@article{tamura_origin_2021,
	title = {The origin of unidirectional charge separation in photosynthetic reaction centers: nonadiabatic quantum dynamics of exciton and charge in pigment–protein complexes},
	volume = {12},
	issn = {2041-6520},
	url = {https://dx.doi.org/10.1039/d1sc01497h},
	doi = {10.1039/d1sc01497h},
	number = {23},
	urldate = {2026-12-01},
	journal = {Chemical Science},
	author = {Tamura, Hiroyuki and Saito, Keisuke and Ishikita, Hiroshi},
	month = jun,
	year = {2021},
	pmid = {34194703},
	pages = {8131--8140},
}

@article{maity_multiscale_2025,
	title = {Multiscale {Simulation} of {Primary} {Charge} {Separation} {Mechanisms} in an {LH1}-{RC} {Complex}},
	volume = {5},
	url = {https://dx.doi.org/10.1021/jacsau.5c01095},
	doi = {10.1021/jacsau.5c01095},
	number = {11},
	urldate = {2026-12-01},
	journal = {JACS Au},
	author = {Maity, Sayan and Kleinekathöfer, Ulrich},
	month = nov,
	year = {2025},
	pmid = {41311963},
	pages = {5609--5625},
}

\end{document}